\pdfoutput=1
\documentclass[aps,prl,reprint,superscriptaddress,amsmath,amssymb,floatfix]{revtex4-2}

\usepackage{graphicx}
\usepackage[dvipsnames]{xcolor}
\usepackage{dsfont}
\usepackage{tikz}
\usetikzlibrary{arrows.meta}
\usepackage[colorlinks=true,allcolors=blue]{hyperref}
\newcommand{\dlog}{\operatorname{dlog}}
\renewcommand{\d}{\mathrm{d}}
\newcommand{\Li}{\operatorname{Li}}
\newcommand{\omb}{\omega}
\newcommand{\tr}{\operatorname{tr}}
\newcommand{\Pexp}{\operatorname{Pexp}}

\begin{document}
\title{
All-order motivic solutions to the Fishnet Quantum Spectral Curve via Knizhnik--Zamolodchikov equations and the single-valuedness of the spectrum}
\author{Mehregan Doroudiani}
\email{m.doroudiani@soton.ac.uk}
\affiliation{%
School of Physics and Astronomy, University of Southampton, Southampton, SO17 1BJ, UK
}%
\author{\"Omer G\"urdo\u gan}
\email{o.c.gurdogan@soton.ac.uk}
\affiliation{%
School of Physics and Astronomy, University of Southampton, Southampton, SO17 1BJ, UK
}%
\author{Julius Julius}
\email{julius.julius@phys.ens.fr}
\affiliation{%
Laboratoire de Physique de l'\'Ecole Normale Sup\'erieure,
Universit\'e Paris Sciences et Lettres, Centre National de la Recherche
Scientifique, Sorbonne Universit\'e, Universit\'e Paris Cit\'e,
24 rue Lhomond, 75005 Paris, France
}%

\begin{abstract}
We construct all-order analytic solutions to the Quantum Spectral Curve for the Fishnet Model using Knizhnik--Zamolodchikov (KZ) equations. This reduces the perturbative problem to matrix multiplication. We find that the quantisation conditions are a double-copy pairing of the solutions of these equations, leading to the single-valuedness of the spectrum. The properties of the observables under the Galois symmetries of motivic periods directly follow from the KZ form of the Baxter equation.
\end{abstract}

\maketitle

\leavevmode\textit{Introduction.---} A question that drives many research efforts in Quantum Field Theory (QFT) is what classes of  numbers and functions represent its observables. This is a question of both practical and conceptual importance and paves the way to understanding QFT through the properties of its observables.

From a perturbative point of view, Feynman parameter representations manifest that  the Laurent coefficients of dimensionally regulated Feynman integrals are \emph{periods} \cite{KontsevichZagier2001,Bogner2009Periods}, but often observables are expressed in terms of vastly restricted subclasses of periods \cite{Broadhurst1997Knots,Schnetz2014Graphical}. To determine what kind of periods show up in a given observable, one approach is to analyse the underlying geometry defined by the contributing Feynman integrals as well as intricate computations of associated homology and cohomologies \cite{Brown2017Coaction}. Typically, these calculations are not only very difficult but also they tell only part of the story.

As an integrable QFT, the Fishnet Model~\cite{GurdoganKazakov2016} is an excellent toy model for understanding the nature of periods in Quantum Field Theory. It is a model of two $N_c\times N_c$ matrix-valued scalar fields with the interaction~\cite{GurdoganKazakov2016}
\begin{equation}
  \mathcal{L}_{\text{fishnet}}=N_c\,\xi^2\,\tr\bigl(\phi_1^\dagger\phi_2^\dagger\phi_1\phi_2\bigr),
\end{equation}
where $\xi$ is the coupling constant. In the large $N_c$ limit that we are interested in, the interaction allows only a single Feynman diagram to contribute to several quantities at a given loop order~\cite{GurdoganKazakov2016}. This fact connects certain Feynman integrals to integrable systems~\cite{Zamolodchikov1980,Gromov2018Fishnet}.

\looseness=-1
The idea of motivic periods has transformed our understanding of QFT observables. The coaction of motivic periods~\cite{Brown2012Decomposition,Brown2017Coaction} provides a framework for expressing constraints on the numbers that can appear in an observable. For example, the conjectured closure of the periods of $\phi^4$ theory under it has helped computations of Feynman periods enormously~\cite{PanzerSchnetz2017Coaction}.

A further remarkable property that many observables in QFT have is single-valuedness. Single-valued Multiple Zeta Values (MZVs) are the values at 1 of single-valued multiple polylogarithms (MPLs)~\cite{Brown2004SV,BrownSVPeriods}, and are obtained from motivic MZVs by a ``single-valued map''~\cite{BrownSVPeriods}. It is established that this map takes the coefficients of tree-level open-string amplitudes to those of closed-string amplitudes~\cite{Stieberger2014SV,StiebergerTaylor2014,SchlottererSchnetz2019,BrownDupont2021Superstring}, in line with the ``double copy''~\cite{BrownDupont2021DoubleCopy,VanhoveZerbini2022}. Anomalous dimensions sometimes turn out to be single-valued MZVs~\cite{Gurdogan2021CosmicWheels}, and single-valuedness is an assumption that turns into a powerful constraint for the computation of string amplitudes in $AdS$ space~\cite{Alday2022AdSVS}. Single-valued MZVs were also observed, without an analytic explanation, in the perturbative spectrum of planar $\mathcal N=4$ super-Yang--Mills theory obtained from the Quantum Spectral Curve (QSC)~\cite{MarboeVolin2015}. In this Letter we show that the quantisation conditions for the QSC of the Fishnet Model amount to single-valued pairings of periods. A similar single-valued structure appears in the quantisation of the non-compact spin chains of high-energy QCD~\cite{JanikWosiek1999Odderon,DerkachovKorchemskyKotanskiManashov2002} and of the two-dimensional fishnet~\cite{EkhammarEtAl2026FishnetSpectrum,BerciniEtAl2026Fishnets}, and we expect the construction to extend beyond Fishnet models.

The simplest observables in the Fishnet Model are the two-point functions $\langle 0 | \tr\bigl((\phi_1^\dagger)^J\bigr)\,\tr\bigl(\phi_1^J\bigr) |0 \rangle$. These are fixed by their anomalous dimensions $\delta=\Delta-J$, where $\Delta$ is the scaling dimension of $\tr(\phi_1^J)$, or the ``spectrum'', and perturbative expansions are expressed in terms of nested wheel integrals with $J$ spokes~\cite{GurdoganKazakov2016,Gromov2018Fishnet,BassoZhong2019Vacuum}. In terms of Feynman periods the anomalous dimensions correspond to the periods obtained by renormalised Feynman rules~\cite{GurdoganKazakov2016,Gromov2018Fishnet,Panzer2015Hyperlogarithms}. We consider these operators with $J\geq3$, perturbatively in $\xi$.

The QSC formalism for the spectral problem in the Fishnet Model was developed in \cite{Gromov2018Fishnet,Kazakov2018QSCReview}, building on the QSC of planar $\mathcal N=4$ super-Yang--Mills theory~\cite{GromovKazakovLeurentVolin2014}. In this formalism the spectrum can be obtained by quantising the solutions of the Baxter equation~\cite{Baxter1972}, a fourth-order finite difference equation (FDE) for the $Q$-functions $q(u)$
\begin{equation}
  0 = \sum_{n=-2}^{2} \mathcal{P}_n(u)\, q^{[2n]}(u)\,,
  \label{eq:baxterfde}
\end{equation}
where $\mathcal{P}_n(u)$ are Laurent polynomials in $u$  whose coefficients depend on $\delta$ and the other charges, and $f^{[\pm k]}(u)=f(u\pm ik/2)$.

Analytic results for $J=3$ have been obtained through an iterative process up to 24 loops~\cite{Gurdogan2021CosmicWheels}, perturbatively in $\xi^6$, whose powers count the frames of the wheel graphs. These results have been used to observe a pattern in the coactions of motivic uplifts of the solutions $q$ of the Baxter equation~\cite{Gurdogan2021CosmicWheels} and in the spectral data which is expressed in terms of single-valued MZVs~\cite{Gurdogan2021CosmicWheels}. We derive the single-valuedness of the spectrum at every order and the conjectured coaction relations.

To this end we transform the Baxter FDE to a Knizhnik--Zamolodchikov (KZ) system of differential equations through Mellin transforms, which were used effectively in \cite{FaddeevKorchemsky1995QCD,DerkachovKorchemskyKotanskiManashov2002,CavagliaGrabnerGromovSever2020Colour}. We express its solutions as path-ordered exponentials. This reduces the problem of QSC at any order to merely matrix multiplication, as matrix representations of the KZ equation and its Drinfel'd associator do for the $\alpha'$-expansion of string amplitudes~\cite{Broedel2014Drinfeld} and for the canonical differential equations of Feynman integrals~\cite{HennSmirnovSmirnov2013,Claasen2026LieAlgebra}. In this formalism we are able to express the spectrum as well as the other conserved charges of the integrability setup manifestly in terms of single-valued MZVs. Finally we show that the coaction properties follow from the KZ equation as a result of a double-copy procedure.

\leavevmode\textit{The Knizhnik--Zamolodchikov equation.---}The MZVs, $\zeta_{n_1,\ldots,n_r}=\sum_{k_1>\cdots>k_r\geq1}k_1^{-n_1}\cdots k_r^{-n_r}$, and MPLs that are ubiquitous in QFT are generated by the solution of the Knizhnik--Zamolodchikov equation~\cite{Knizhnik1984KZ,Drinfeld1991,LeMurakami1996Kauffman}
\begin{equation}
  \d \Psi = A\Psi =  \lambda \left(e_0 \dlog(z)+e_1\dlog(z-1)\right) \Psi
  \label{eq:kzabstract}
\end{equation}
where $e_i$ are formal, non-commuting variables. The parameter $\lambda$ is a book-keeping parameter which in the context of Feynman integrals plays the role of the dimensional regularisation parameter~\cite{Henn2013Canonical}. A formal solution to the KZ equation can be given as a path-ordered exponential
\begin{equation}
  \Psi = \Pexp \int_0^z\! A\,.
  \label{eq:pexp}
\end{equation}
The formal solution~(\ref{eq:pexp}) contains integrals that diverge for $z=0,1$ or $\infty$ and need to be regulated. A choice of solutions regularised at $0$ and $1$ is\begin{equation}
  \Psi_0
  =
  H_0 z^{\lambda e_0}
  \quad
  \Psi_1
  =
  H_1 (1-z)^{\lambda e_1}
\end{equation}
with  $H_0$ and $H_1$ analytic at $z=0$ and $z=1$, respectively, and equal to $1$ there. The two solutions are related to each other by the Drinfel'd associator~\cite{Drinfeld1991}:
\begin{equation}
  \Phi = \Psi_1^{-1} \Psi_0\,.
\end{equation}
The associator does not depend on $z$ and the expansion coefficients in $\lambda$ in the form of words in non-commuting letters $e_0$ and $e_1$ multiplying MZVs generate all such numbers~\cite{LeMurakami1996Kauffman}.

\leavevmode\textit{Solving Baxter equations via Mellin transforms.---}Perturbative solutions to the Baxter FDE are well known to be expressible in terms of Multiple Hurwitz Zeta Functions $\eta$ with coefficients polynomial in $u$~\cite{LeurentVolin2013,MarboeVolin2015,Gromov2018Fishnet}. Equivalently, they are combinations of Mellin transforms of MPLs with a rational prefactor~\cite{KanekoXuYamamoto2021Hurwitz}, as in
\begin{equation}
 \begin{aligned}
  \eta_{s_1,\ldots,s_k}(u)&=\sum_{n_1>\cdots>n_k\geq0}\,\prod_{j=1}^k\frac{1}{(u+in_j)^{s_j}}\\
  &=\frac{1}{i^{s_1+\cdots+s_k}}\int_0^1\!\frac{\d\omega}{\omega}\,\frac{(1-\omega)^{-iu}}{1-\omega}\,\Li_{\underline w}(\omega),
 \end{aligned}
\end{equation}
where $\Li_{\underline w}$ are the MPLs and for $s_j\geq2$ the indices are $\underline w=(1^{s_k-1},2,1^{s_{k-1}-2},\ldots,2,1^{s_1-2})$, with $1^n$ standing for $n$ indices equal to one.
Motivated by the structure of the perturbative results we Mellin transform the $q$-function~\cite{DerkachovKorchemskyKotanskiManashov2002} using the ansatz
\begin{equation}
  q(u)
  =
  \int_0^1\! \d\omega\, \frac{(1-\omega)^{-iu}}{\omega^2}\,
  Q(\omega),
  \label{eq:mellinq}
\end{equation}
and we call the functions $Q(\omega)$ the \emph{Mellin densities}.

The Baxter FDE (\ref{eq:baxterfde}) implies an ODE for the Mellin densities $Q(\omb)$, which we find takes the form of a KZ equation (\ref{eq:kzabstract}) with variable $\omb$, where the letters $e_0$ and $e_1$ are represented by $2J \times 2J$ matrices $M_0$ and $M_1$, and the solutions $\Psi$ are also $2J \times 2J$ matrices $\Psi(\omb)$ built out of all solutions $Q_i$ and their derivatives for a $2J$th-order ODE for operators of length $J$. We construct these residues exactly at every $J$ by a finite rational change of basis (cf.\ Supplemental Material). They are rational in the charges and jointly nilpotent at zero coupling, so each order in $\xi$ involves only finitely many MZVs. We therefore do not need the book-keeping parameter $\lambda$ and set $\lambda=1$. A particular solution is obtained by projecting the solution in Equation (\ref{eq:pexp}) onto a vector $v_i$ and picking the first row of the matrix:
\begin{equation}
  Q_i(\omb)
  =
  \bigl(\Psi(\omb)v_i\bigr)_1\,,
\end{equation}
where $(\cdot)_1$ denotes the first component of a vector, or $q(u)$ by the matrix elements of the Mellin transformed solutions
\begin{equation}
  q_i(u)
  =
  \bigl(\psi(u)v_i\bigr)_1\,,\quad  \psi(u)= \int_0^1\! \d \omb\, \frac{(1-\omb)^{-iu}}{\omb^2} \Psi(\omb)\,.
\end{equation}
Here $\Psi$ is the solution normalised at $\omb=0$, of the form $\Psi_0$ with $H_0(0)=\mathds 1$, and Mellin integrals that diverge at $\omb=0$ are defined by analytic continuation in the exponents of the $Q_i$ there.

The large $u$ asymptotics can be inferred by Watson's lemma~\cite{Watson1918,DLMF} on the expansion of the functions near $\omb=0$. In particular one has
\begin{equation}
  q=u^{\alpha}(1+\mathcal{O}(1/u))
\,\Leftrightarrow\,
Q{}=\frac{i^{\alpha}}{\Gamma(-\alpha)}\,\omb^{\,1-\alpha}(1+\mathcal{O}(\omb))\,.
\end{equation}
The factor in front of $\omb^{\,1-\alpha}$ fixes the normalisation of the $v_i$. We see that the non-integer parts of the asymptotics are fixed by the $M_0$ eigenvalues of $v_i$, and the $v_i$ can be chosen as eigenvectors of the matrix $S$, introduced below, that implements the reflection $u\to-u$ on $\Psi$:
\begin{equation}
  \renewcommand{\arraystretch}{1.4}
  \begin{array}{lcccc}
    \text{Solution} & 1 &2  &3 &4 \\
    \hline\noalign{\vskip 2pt}
    \text{asymptotics} &  u^{3-\frac{J+\Delta}{2}}& u^{2-\frac{J+\Delta}{2}}& u^{1+\frac{\Delta-J}{2}}&u^{\frac{\Delta-J}{2}}\\
    \text{$M_0$ eigenvalue}&\frac{\Delta-J}{2}&\frac{\Delta-J}{2}&\frac{J-\Delta}{2}&\frac{J-\Delta}{2}\\
    \text{$S$ eigenvalue}&(-1)^J&(-1)^{J+1}&+1&-1
  \end{array}
  \label{eq:table}
\end{equation}
 We organise the constant vectors $v_i$ together with the kernel of $M_0$ in a $2J \times 2J$ matrix:
\begin{equation}
  V = \left(  v_1, v_2, v_3, v_4,\, \operatorname{ker}M_0 \right)\,.
\end{equation}

\leavevmode\textit{Quantisation conditions in Mellin space and single-valuedness.---}The four functions $q_i(-u)$, which also solve the Baxter equation, are therefore linearly dependent on the four $q_i(u)$.
The quantisation condition~\cite{Gromov2018Fishnet,GromovSever2020Holographic,CavagliaGromovLevkovich2021Gluing} is a condition on this linear dependence:
\begin{equation}
  q_i(-u) = \Omega_i{}^j q_j(u),\quad\Omega_1{}^2=\Omega_2{}^1=\Omega_3{}^4=\Omega_4{}^3=0,
  \label{eq:quantOmega}
\end{equation}
with $\Omega_i{}^j$  $i$-periodic in $u$. Since $v_1,v_2$ and $v_3,v_4$ have equal $M_0$ eigenvalues, these zeros mean that $q_i(-u)$ has no contribution from the other $q_j(u)$ with the same $M_0$ eigenvalue. We rephrase these conditions in terms of the associator. Using this formalism we then show that these conditions are equivalent to a single-valued pairing of the solutions.

The substitution $u\to -u$ translates to $\omb \to \frac{\omb}{\omb-1}$ and the replacement of the integration contour from $[0,1]$ to $(-\infty, 0)$:
\begin{equation}
  \psi(-u)
  =
  \int_{-\infty}^0\! \d \omb\,  \frac{(1-\omb)^{-iu}}{\omb^2} \Psi\left(\frac{\omb}{\omb-1}\right)\,.
  \label{eq:psiminusudef}
\end{equation}
The transformation $\omb \to \frac{\omb}{\omb-1}$ is a symmetry of the singularities at $0$, $1$, and $\infty$ and of the KZ equation. This allows the quantity $\psi(-u)$ to be expressed in terms of the original $\psi(u)$. The change of variable amounts to the conjugation of the matrices by an operator $S$ that exchanges the residues at $\omb =1$ and $\infty$ and leaves the one at $\omb=0$ invariant\begin{equation}
  S M_0 S^{-1}=M_0\qquad S M_\infty S^{-1}= M_1\,,
  \label{eq:sconjugate}
\end{equation}
where $M_\infty=-M_0-M_1$ is the residue at $\omb=\infty$. Upon also taking into account the change of contour, with the monodromy matrices $U_0=e^{2\pi iM_0}$ and $U_1=\Phi^{-1}e^{2\pi iM_1}\Phi$ of $\Psi$ around $\omb=0$ and $\omb=1$, the relation for the first row of $\psi$, which gives the $q_i$ becomes
\begin{equation}
 \begin{aligned}
  \bigl(\psi(-u)\bigr)_1&=
  -\bigl(\psi(u)\bigr)_1(1-e^{2\pi u }U_1)\\
  &\quad\times(1-e^{2\pi u} U_0 U_1)^{-1}
  e^{i\pi M_0}S,
 \end{aligned}
  \label{eq:psiminusuid}
\end{equation}
which is further explained in the End Matter.

Let $V_0$ be the span of $v_1,\ldots,v_4$ in $V$ and $P$ the projector onto $V_0$. On $V_0$, Eq.~(\ref{eq:psiminusuid}) gives
\begin{equation}
 \Omega^T=-\bigl(\mathds 1-(U_0-\mathds 1)Z\bigr)^{-1}e^{i\pi M_0}S,\quad Z=\sum_{n\geq1}e^{2\pi nu}\,PU_1^n,
 \label{eq:OmegaW}
\end{equation}
where $U_0$ and $e^{i\pi M_0}S$ are diagonal. In powers of $e^{2\pi u}$, the zeros in Eq.~(\ref{eq:quantOmega}) require the vanishing of the matrix elements
$  (V^{-1}U_1^nV)_{k,l} = 0$ for $(k,l)\in\{(1,2),(2,1),(3,4),(4,3)\}$ and $n\in \mathbb{N}$. Since $M_1^J=0$ (Supplemental Material), only $J$ of these conditions are independent, and they can be written as\begin{equation}
    (V^{-1}\Phi^{-1} M_1^n \Phi V)_{k,l} = 0\,,\qquad n=0,\dotsc,J-1,\label{eq:quantPhi}
  \end{equation}
  for the same $(k,l)$.
  The quantisation conditions can also be expressed in terms of the higher-order generalisation $W$ of the Wronskian bilinear pairings:
  \begin{equation}
    W(v_3, U_1^n v_1) = 0 = W(v_4, U_1^n v_2)\qquad n=0,\dotsc,J-1\,,
    \label{eq:quantW}
  \end{equation}
  where $W(a,b)=a^TWb$ and $W$ is defined, uniquely up to a constant factor \footnote{At $J=3$, where the Baxter equation factorises, there are two such $W$, a symmetric and an alternating one, and the conditions above hold for the symmetric one.} by
  \begin{equation}
    M_i^{T} W + W M_i = 0\,,\qquad i=0,1\,.
    \label{eq:Kdef}
  \end{equation}
  It also satisfies $S^TWS=(-1)^{J+1}W$, so by Eq.~(\ref{eq:table}) $W$ pairs $v_1$ only with $v_4$ and $v_2$ only with $v_3$.

\leavevmode\textit{Single-valuedness of the spectrum.---} In our formalism we develop a new perspective on the quantisation of the QSC based on single-valuedness of the spectrum as well as the other charges.  The quantisation conditions are equivalent to a single-valued pairing of the solutions, and comparing this pairing with Brown's single-valued solution of the KZ equation~\cite{Brown2004SV} turns them into equations whose only transcendental numbers are single-valued MZVs.

When $\omb$ goes around $0$ or $1$, $\Psi(\omb)$ picks up the monodromy $U_i$, while $\overline{\Psi(\omb)}$, whose argument goes around the opposite way, picks up $U_i^{-1}$. For a constant matrix $R$, the normalised double-copy pairing
\begin{equation}
 \Psi^{\rm sv}(\omb)=\Psi(\omb)\,R\,\overline{\Psi(\omb)}^{\,T}R^{-1},
 \label{eq:Psisv}
\end{equation}
therefore becomes $\Psi(\omb)U_iR(U_i^{-1})^T\,\overline{\Psi(\omb)}^{\,T}R^{-1}$, and it is single-valued when
\begin{equation}
 U_iR=RU_i^T,\qquad i=0,1.
 \label{eq:Bselfadj}
\end{equation}
The quantisation conditions~(\ref{eq:quantOmega}) are equivalent to the existence of such an $R$ that is antisymmetric. (The existence and the construction of this operator are discussed in the End Matter.) The construction in Eq.~(\ref{eq:Psisv}) is therefore different from that of the generating series of single-valued polylogarithms in~\cite{Brown2004SV,Frost2024ZetaCoaction}. That construction exists for any KZ equation, because its second factor is not built from $\Psi$ but is the series with reversed words, with $e_1$ replaced by a modified letter. As a bilinear form, $R^{-1}$ pairs the physical solutions such that
\begin{equation}
 RWv_1\propto v_3,\qquad RWv_4\propto v_2.
 \label{eq:Rpairs}
\end{equation}

Since only its first factor depends on $\omb$, $\Psi^{\rm sv}$ satisfies the equations
\begin{equation}
 \begin{aligned}
  \partial_{\omb}\Psi^{\rm sv}&=\left(\frac{M_0}{\omb}+\frac{M_1}{\omb-1}\right)\Psi^{\rm sv},\\
  \partial_{\bar\omb}\Psi^{\rm sv}&=
      \Psi^{\rm sv}
    \left(
      \frac{M_0}{\bar\omb}
      +
      \frac{(\Phi^{\rm sv})^{-1}M_1\Phi^{\rm sv}}{\bar\omb-1}
    \right),\end{aligned}
  \label{eq:svKZ}
\end{equation}
where $\Phi^{\rm sv}$ is the single-valued associator~\cite{Brown2004SV,BrownSVPeriods}, a generator for the single-valued MZVs $\zeta^{\rm sv}_{n_1,\ldots,n_r}$, the images of the $\zeta_{n_1,\ldots,n_r}$ under the single-valued map, e.g.\ $\zeta^{\rm sv}_n=2\zeta_n$ for odd $n$. As a single-valued solution of the first equation that behaves as $|\omb|^{2M_0}$ at $\omb=0$, the normalised pairing $\Psi^{\rm sv}$ is Brown's single-valued solution, so it also satisfies the second single-valued KZ equation~\cite{Brown2004SV}. From Eq.~(\ref{eq:Psisv}), $\partial_{\bar\omb}\Psi^{\rm sv}=\Psi^{\rm sv}R\bigl(M_0^T/\bar\omb+M_1^T/(\bar\omb-1)\bigr)R^{-1}$, and comparing with the second equation in Eq.~(\ref{eq:svKZ}) gives\begin{equation}
  R M_0^T R^{-1}
  = M_0,\qquad
  R M_1^T R^{-1}
  = \left(\Phi^{\mathrm{sv}}\right)^{-1}
  M_1
  \Phi^{\mathrm{sv}}\,.\label{eq:quantsv}
\end{equation}
Sandwiching the powers $j=1,\ldots,J-1$ of the second relation, $(\Phi^{\rm sv})^{-1}M_1^j\Phi^{\rm sv}=R(M_1^T)^jR^{-1}$, between $v_1$ and $v_3$ with $W$, and using Eq.~(\ref{eq:Rpairs}), $R^T=-R$ and $W^T=(-1)^{J+1}W$, we find
\begin{equation}
\begin{aligned}
 W\bigl(v_1,&(\Phi^{\rm sv})^{-1}M_1^j\Phi^{\rm sv}v_3\bigr)\\
 &=(-1)^JW(M_1^jv_3,v_1)=-W(v_1,M_1^jv_3),
\end{aligned}
\end{equation}
and similarly\begin{equation}
    W\bigl(v_4,
    \left(\Phi^{\mathrm{sv}}\right)^{-1} M_1^j  \Phi^{\mathrm{sv}} v_2 \bigr) =
    -W(v_4,
    M_1^j v_2)\,.
\end{equation}
These are equations for the charges in which the only transcendental numbers are the single-valued MZVs in $\Phi^{\rm sv}$, since $M_1$, the $v_i$ and $W$ are rational in the charges. Expanded in $\xi$, they fix the charges to all orders through linear equations with a rational determinant, so the spectrum and the other charges are single-valued MZVs. We solve them explicitly for $J=3$, $4$ and $5$ in the Supplemental Material.

\leavevmode\textit{Coaction relations.---}Coaction relations between the fishnet periods in the Q-functions at $J=3$ were found
in~\cite{Gurdogan2021CosmicWheels} from their iterative construction. We derive them in the KZ formalism, together with the coaction of the anomalous dimension, from zeta generators acting on the residues. We apply the coaction to the motivic uplifts of the periods, denoted by a superscript $\mathfrak m$~\cite{Brown2012Decomposition}.

The Drinfel'd associator has the expansion
\begin{equation}
 \begin{aligned}
  \Phi^{\mathfrak m}
  &=
  1+\sum_{w\ \text{odd}} \zeta^{\mathfrak m}_w P_w\\
  &\quad + \text{(terms with $\zeta_2^{\mathfrak m}$, products and higher depth)}\,,
 \end{aligned}
\end{equation}
with $P_w$ being Lie polynomials in the residues, which define the genus-zero zeta generator
$\sigma_w$~\cite{Frost2024ZetaCoaction,Dorigoni2026ZetaGenerators} through its action on the letters,\begin{equation}
  \sigma_w(e_0)=0\,,\qquad \sigma_w(e_1)=[e_1,P_w]\,.
\end{equation}
The infinitesimal coaction $\partial_w$, which keeps the terms with $\zeta^{\mathfrak m}_w$ in the first entry, acts through
the zeta generator on the motivic uplift $\Psi^{\mathfrak m}$ of the formal
solution~(\ref{eq:pexp}), normalised at $\omb=0$, and on the
associator~\cite{Brown2012Decomposition,Frost2024ZetaCoaction,Frost2026ZetaCoaction},
\begin{equation}
 \partial_w\Psi^{\mathfrak m}=\sigma_w(\Psi^{\mathfrak m}),\qquad
 \partial_w\Phi^{\mathfrak m}=P_w\Phi^{\mathfrak m}+\sigma_w(\Phi^{\mathfrak m}),
 \label{eq:coactionPsi}
\end{equation}
where $\sigma_w$ acts only on the words in $e_0$ and $e_1$, and the extra term
$P_w\Phi^{\mathfrak m}$ comes from the endpoint $\omb=1$.

For the Fishnet spectral problem with concrete matrix representations $M_i$, the zeta generators act on the residues through the matrices
\begin{equation}
 S_w=[M_1,P_w(M_0,M_1)],\qquad S_0=[M_1,M_0],
 \label{eq:Sw}
\end{equation}
where $S_0$ corresponds to $P_0=e_0$. They are the images of $\sigma_w(e_1)$, so they represent the action of the zeta generators, not the generators themselves. Since the $S_w$ are $2J\times2J$
matrices, only finitely many are linearly independent, and a linear
relation among them, with coefficients that depend only on the charges, is
a relation among the coactions of the solutions and of the Mellin densities $Q_i$,
\begin{equation}
 S_w=\sum_kc_w^{(k)}S_k\quad\Longrightarrow\quad
 \partial_w\Psi^{\mathfrak m}=\sum_kc_w^{(k)}\,\partial_k\Psi^{\mathfrak m}.
 \label{eq:Swrel}
\end{equation}
Here $\partial_0$, defined with $P_0$ in place of $P_w$, is not part of the coaction, but the relations close only with it. At $J=3$ and zeroth order in $\delta$, for example, the
relation for $S_5$ in the Supplemental Material reduces to
$S_7=-\tfrac{63}{4}\,\xi^6S_3$.

The Q-functions do not inherit these relations at generic $u$, because the
Mellin integral creates periods of its own. At $u=0$ and $J=3$, however, the
Mellin integral is given by the associator, whose coaction is the second
formula in Eq.~\eqref{eq:coactionPsi}. At zeroth order in $\delta$ this
gives, for the Q-function with asymptotics $u^{(3-\Delta)/2}$ studied
in~\cite{Gurdogan2021CosmicWheels}, the relation conjectured there,
\begin{equation}
 \partial_7q^{\mathfrak m}(0)=-\frac{63}{4}\,\xi^6\,\partial_3q^{\mathfrak m}(0),
 \label{eq:conj1}
\end{equation}
which we derive in the Supplemental Material. It is the first instance of
$c_k^{-1}\partial_kq^{\mathfrak m}(0)=-c_{k-4}^{-1}\,\xi^6\,\partial_{k-4}q^{\mathfrak m}(0)$,
$k\equiv3$ mod $4$, with the rational constants $c_k$ of~\cite{Gurdogan2021CosmicWheels}, $c_3=1$ and $c_7=\tfrac{63}{4}$.

The charges inherit relations of the same kind. Written through the
associator, the quantisation conditions are equations $F(p,\xi)=0$ for the
charges $p$ with MZV coefficients, which also hold for the motivic uplifts. Since
$\partial_w$ is a derivation, applying it to them gives
\begin{equation}
 \frac{\partial F}{\partial p}\,\partial_wp+\partial_wF\big|_p=0,
 \label{eq:coactionCharge}
\end{equation}
where $\partial_wF|_p$ acts on the MZVs in $F$ at fixed $p$ and is linear in $P_w(M_0,M_1)$. A relation among the
$S_w$ determines the corresponding combination of the $P_w(M_0,M_1)$ up to a
multiple of $M_0$ and a matrix that commutes with $M_1$, so it gives a
relation among the $\partial_wp$ whenever these two terms drop out of $F$.
At $J=3$ they do, and the relation for $S_5$ gives, at fixed $\xi$, the
coaction of the anomalous dimension,
\begin{equation}
 \partial_7\delta=-\Bigl(\frac{63\,\xi^6}{(2+\delta)^2}+\frac{23}{384}\,\delta^4\Bigr)\partial_3\delta
 +\frac{47}{96}\,\delta^2\,\partial_5\delta.
 \label{eq:coactionDelta}
\end{equation}
Its coefficients depend on $\delta$ because the $S_w$ depend on the
charges. Expanding in $\xi^6$, the coefficient of $\xi^{6n}$ expresses
$\partial_7\left.\delta\right|_{\xi^{6n}}$ through the $\partial_3\left.\delta\right|_{\xi^{6k}}$ and $\partial_5\left.\delta\right|_{\xi^{6k}}$ with $k<n$, for example
$\partial_7\left.\delta\right|_{\xi^{18}}=-\frac{63}{4}\bigl(\partial_3\left.\delta\right|_{\xi^{12}}-\left.\delta\right|_{\xi^{6}}\,\partial_3\left.\delta\right|_{\xi^{6}}\bigr)$. We derive the
relation in the Supplemental Material.

\leavevmode\textit{Conclusions.---}
In this Letter we solved the fishnet QSC by transforming the Baxter equation into a Knizhnik--Zamolodchikov system, and quantising the solutions through a double-copy procedure. In this approach the QSC manifests the characterising properties of the observables that it describes. Namely the single-valuedness of the spectrum and of all other charges, so far an observation~\cite{Gurdogan2021CosmicWheels}, follows from the QSC at every order.

We demonstrated the  efficiency of our approach by using it to compute anomalous dimensions and other charges to several wrapping orders, limiting ourselves to what is practically presentable in this Letter.

Our solutions as formal series generate perturbative results at any order. The path-ordered exponentials we provide open the door to the generation of non-perturbative results through resurgent analysis. 

We expect that our approach is applicable to the Quantum Spectral Curve description of several other quantities, for example the spectrum of planar $\mathcal N=4$ super-Yang--Mills. Given the recent understanding of structure constants in terms of Q-functions \cite{Ekhammar2026StructureConstants}, we expect that our approach will shed light on the properties of more general observables in QFT.

\begin{acknowledgments}
We thank Francis Brown, Nikolay Gromov, Oliver Schlotterer and Evgeny
Sobko for discussions at various stages of this work. \"OCG acknowledges the support of the Royal Society
University Research Fellowship URF\textbackslash R1\textbackslash221236 as
well as the STFC consolidated grant ST/X000583/1. The work of JJ is supported by the European Union (ERC, FUNBOOTS, project number 101043588). JJ thanks the University of Southampton for hospitality during the initial phase of the collaboration. JJ expresses gratitude to the people of India for
their continuing support towards the study of basic sciences. MD is supported by the
ERE grant RF\textbackslash ERE\textbackslash221103 associated with the
Royal Society University Research Fellowship URF\textbackslash
R1\textbackslash221236, and in part by a grant of access to OpenAI models
through the ChatGPT for Academic Researchers program. 
\end{acknowledgments}

\leavevmode\textit{Statement on the use of Artificial Intelligence.---} The KZ form of the $J=3$ problem was first constructed by Anthropic's Claude LLMs, using the authors' existing results in Mellin space. Extending this to all $J$ and relating the quantisation conditions to Brown's single-valued solution follow the authors' ideas, materialised with AI assistance, using LLMs of Anthropic and OpenAI. AI was furthermore used in the implementation of the formalism to produce the results presented. The material in this Letter represents the authors' own understanding.

\bibliography{allJkz}

\begin{thebibliography}{56}%
\makeatletter
\providecommand \@ifxundefined [1]{%
 \@ifx{#1\undefined}
}%
\providecommand \@ifnum [1]{%
 \ifnum #1\expandafter \@firstoftwo
 \else \expandafter \@secondoftwo
 \fi
}%
\providecommand \@ifx [1]{%
 \ifx #1\expandafter \@firstoftwo
 \else \expandafter \@secondoftwo
 \fi
}%
\providecommand \natexlab [1]{#1}%
\providecommand \enquote  [1]{``#1''}%
\providecommand \bibnamefont  [1]{#1}%
\providecommand \bibfnamefont [1]{#1}%
\providecommand \citenamefont [1]{#1}%
\providecommand \href@noop [0]{\@secondoftwo}%
\providecommand \href [0]{\begingroup \@sanitize@url \@href}%
\providecommand \@href[1]{\@@startlink{#1}\@@href}%
\providecommand \@@href[1]{\endgroup#1\@@endlink}%
\providecommand \@sanitize@url [0]{\catcode `\\12\catcode `\$12\catcode
  `\&12\catcode `\#12\catcode `\^12\catcode `\_12\catcode `\%12\relax}%
\providecommand \@@startlink[1]{}%
\providecommand \@@endlink[0]{}%
\providecommand \url  [0]{\begingroup\@sanitize@url \@url }%
\providecommand \@url [1]{\endgroup\@href {#1}{\urlprefix }}%
\providecommand \urlprefix  [0]{URL }%
\providecommand \Eprint [0]{\href }%
\providecommand \doibase [0]{https://doi.org/}%
\providecommand \selectlanguage [0]{\@gobble}%
\providecommand \bibinfo  [0]{\@secondoftwo}%
\providecommand \bibfield  [0]{\@secondoftwo}%
\providecommand \translation [1]{[#1]}%
\providecommand \BibitemOpen [0]{}%
\providecommand \bibitemStop [0]{}%
\providecommand \bibitemNoStop [0]{.\EOS\space}%
\providecommand \EOS [0]{\spacefactor3000\relax}%
\providecommand \BibitemShut  [1]{\csname bibitem#1\endcsname}%
\let\auto@bib@innerbib\@empty
\bibitem [{\citenamefont {Kontsevich}\ and\ \citenamefont
  {Zagier}(2001)}]{KontsevichZagier2001}%
  \BibitemOpen
  \bibfield  {author} {\bibinfo {author} {\bibfnamefont {M.}~\bibnamefont
  {Kontsevich}}\ and\ \bibinfo {author} {\bibfnamefont {D.}~\bibnamefont
  {Zagier}},\ }\bibfield  {title} {\bibinfo {title} {Periods},\ }in\ \href
  {https://doi.org/10.1007/978-3-642-56478-9_39} {\emph {\bibinfo {booktitle}
  {Mathematics Unlimited --- 2001 and Beyond}}},\ \bibinfo {editor} {edited by\
  \bibinfo {editor} {\bibfnamefont {B.}~\bibnamefont {Engquist}}\ and\ \bibinfo
  {editor} {\bibfnamefont {W.}~\bibnamefont {Schmid}}}\ (\bibinfo  {publisher}
  {Springer Berlin Heidelberg},\ \bibinfo {year} {2001})\ pp.\ \bibinfo {pages}
  {771--808}\BibitemShut {NoStop}%
\bibitem [{\citenamefont {Bogner}\ and\ \citenamefont
  {Weinzierl}(2009)}]{Bogner2009Periods}%
  \BibitemOpen
  \bibfield  {author} {\bibinfo {author} {\bibfnamefont {C.}~\bibnamefont
  {Bogner}}\ and\ \bibinfo {author} {\bibfnamefont {S.}~\bibnamefont
  {Weinzierl}},\ }\bibfield  {title} {\bibinfo {title} {Periods and {Feynman}
  integrals},\ }\href {https://doi.org/10.1063/1.3106041} {\bibfield  {journal}
  {\bibinfo  {journal} {J. Math. Phys.}\ }\textbf {\bibinfo {volume} {50}},\
  \bibinfo {pages} {042302} (\bibinfo {year} {2009})},\ \Eprint
  {https://arxiv.org/abs/0711.4863} {arXiv:0711.4863 [hep-th]} \BibitemShut
  {NoStop}%
\bibitem [{\citenamefont {Broadhurst}\ and\ \citenamefont
  {Kreimer}(1997)}]{Broadhurst1997Knots}%
  \BibitemOpen
  \bibfield  {author} {\bibinfo {author} {\bibfnamefont {D.~J.}\ \bibnamefont
  {Broadhurst}}\ and\ \bibinfo {author} {\bibfnamefont {D.}~\bibnamefont
  {Kreimer}},\ }\bibfield  {title} {\bibinfo {title} {Association of multiple
  zeta values with positive knots via {Feynman} diagrams up to 9 loops},\
  }\href {https://doi.org/10.1016/S0370-2693(96)01623-1} {\bibfield  {journal}
  {\bibinfo  {journal} {Phys. Lett. B}\ }\textbf {\bibinfo {volume} {393}},\
  \bibinfo {pages} {403} (\bibinfo {year} {1997})},\ \Eprint
  {https://arxiv.org/abs/hep-th/9609128} {arXiv:hep-th/9609128} \BibitemShut
  {NoStop}%
\bibitem [{\citenamefont {Schnetz}(2014)}]{Schnetz2014Graphical}%
  \BibitemOpen
  \bibfield  {author} {\bibinfo {author} {\bibfnamefont {O.}~\bibnamefont
  {Schnetz}},\ }\bibfield  {title} {\bibinfo {title} {Graphical functions and
  single-valued multiple polylogarithms},\ }\href
  {https://doi.org/10.4310/CNTP.2014.v8.n4.a1} {\bibfield  {journal} {\bibinfo
  {journal} {Commun. Num. Theor. Phys.}\ }\textbf {\bibinfo {volume} {8}},\
  \bibinfo {pages} {589} (\bibinfo {year} {2014})},\ \Eprint
  {https://arxiv.org/abs/1302.6445} {arXiv:1302.6445 [math.NT]} \BibitemShut
  {NoStop}%
\bibitem [{\citenamefont {Brown}(2017)}]{Brown2017Coaction}%
  \BibitemOpen
  \bibfield  {author} {\bibinfo {author} {\bibfnamefont {F.}~\bibnamefont
  {Brown}},\ }\bibfield  {title} {\bibinfo {title} {{Feynman} amplitudes,
  coaction principle, and cosmic {Galois} group},\ }\href
  {https://doi.org/10.4310/CNTP.2017.v11.n3.a1} {\bibfield  {journal} {\bibinfo
   {journal} {Commun. Num. Theor. Phys.}\ }\textbf {\bibinfo {volume} {11}},\
  \bibinfo {pages} {453} (\bibinfo {year} {2017})},\ \Eprint
  {https://arxiv.org/abs/1512.06409} {arXiv:1512.06409 [math-ph]} \BibitemShut
  {NoStop}%
\bibitem [{\citenamefont {G{\"u}rdo{\u{g}}an}\ and\ \citenamefont
  {Kazakov}(2016)}]{GurdoganKazakov2016}%
  \BibitemOpen
  \bibfield  {author} {\bibinfo {author} {\bibfnamefont {{\"O}.}~\bibnamefont
  {G{\"u}rdo{\u{g}}an}}\ and\ \bibinfo {author} {\bibfnamefont
  {V.}~\bibnamefont {Kazakov}},\ }\bibfield  {title} {\bibinfo {title} {New
  integrable {4D} quantum field theories from strongly deformed planar
  {$\mathcal{N}=4$} supersymmetric {Yang--Mills} theory},\ }\href
  {https://doi.org/10.1103/PhysRevLett.117.201602} {\bibfield  {journal}
  {\bibinfo  {journal} {Phys. Rev. Lett.}\ }\textbf {\bibinfo {volume} {117}},\
  \bibinfo {pages} {201602} (\bibinfo {year} {2016})},\ \bibinfo {note}
  {[Publisher's Note: Phys. Rev. Lett. 117 (2016) 259903,
  doi:10.1103/PhysRevLett.117.259903]},\ \Eprint
  {https://arxiv.org/abs/1512.06704} {arXiv:1512.06704 [hep-th]} \BibitemShut
  {NoStop}%
\bibitem [{\citenamefont {Zamolodchikov}(1980)}]{Zamolodchikov1980}%
  \BibitemOpen
  \bibfield  {author} {\bibinfo {author} {\bibfnamefont {A.~B.}\ \bibnamefont
  {Zamolodchikov}},\ }\bibfield  {title} {\bibinfo {title} {``{Fishing-net}''
  diagrams as a completely integrable system},\ }\href
  {https://doi.org/10.1016/0370-2693(80)90547-X} {\bibfield  {journal}
  {\bibinfo  {journal} {Phys. Lett. B}\ }\textbf {\bibinfo {volume} {97}},\
  \bibinfo {pages} {63} (\bibinfo {year} {1980})}\BibitemShut {NoStop}%
\bibitem [{\citenamefont {Gromov}\ \emph {et~al.}(2018)\citenamefont {Gromov},
  \citenamefont {Kazakov}, \citenamefont {Korchemsky}, \citenamefont {Negro},\
  and\ \citenamefont {Sizov}}]{Gromov2018Fishnet}%
  \BibitemOpen
  \bibfield  {author} {\bibinfo {author} {\bibfnamefont {N.}~\bibnamefont
  {Gromov}}, \bibinfo {author} {\bibfnamefont {V.}~\bibnamefont {Kazakov}},
  \bibinfo {author} {\bibfnamefont {G.}~\bibnamefont {Korchemsky}}, \bibinfo
  {author} {\bibfnamefont {S.}~\bibnamefont {Negro}},\ and\ \bibinfo {author}
  {\bibfnamefont {G.}~\bibnamefont {Sizov}},\ }\bibfield  {title} {\bibinfo
  {title} {Integrability of conformal fishnet theory},\ }\href
  {https://doi.org/10.1007/JHEP01(2018)095} {\bibfield  {journal} {\bibinfo
  {journal} {JHEP}\ }\textbf {\bibinfo {volume} {2018}}\bibfield  {number}
  {\bibinfo  {number} { (01)},\ \bibinfo {pages} {095}},\ }\Eprint
  {https://arxiv.org/abs/1706.04167} {arXiv:1706.04167 [hep-th]} \BibitemShut
  {NoStop}%
\bibitem [{\citenamefont {Brown}(2012)}]{Brown2012Decomposition}%
  \BibitemOpen
  \bibfield  {author} {\bibinfo {author} {\bibfnamefont {F.~C.~S.}\
  \bibnamefont {Brown}},\ }\bibfield  {title} {\bibinfo {title} {On the
  decomposition of motivic multiple zeta values},\ }in\ \href
  {https://doi.org/10.2969/aspm/06310031} {\emph {\bibinfo {booktitle}
  {Galois--Teichm{\"u}ller Theory and Arithmetic Geometry}}},\ \bibinfo
  {series} {Adv. Stud. Pure Math.}, Vol.~\bibinfo {volume} {63},\ \bibinfo
  {editor} {edited by\ \bibinfo {editor} {\bibfnamefont {H.}~\bibnamefont
  {Nakamura}}, \bibinfo {editor} {\bibfnamefont {F.}~\bibnamefont {Pop}},
  \bibinfo {editor} {\bibfnamefont {L.}~\bibnamefont {Schneps}},\ and\ \bibinfo
  {editor} {\bibfnamefont {A.}~\bibnamefont {Tamagawa}}}\ (\bibinfo
  {publisher} {Mathematical Society of Japan},\ \bibinfo {year} {2012})\ pp.\
  \bibinfo {pages} {31--58},\ \Eprint {https://arxiv.org/abs/1102.1310}
  {arXiv:1102.1310 [math.NT]} \BibitemShut {NoStop}%
\bibitem [{\citenamefont {Panzer}\ and\ \citenamefont
  {Schnetz}(2017)}]{PanzerSchnetz2017Coaction}%
  \BibitemOpen
  \bibfield  {author} {\bibinfo {author} {\bibfnamefont {E.}~\bibnamefont
  {Panzer}}\ and\ \bibinfo {author} {\bibfnamefont {O.}~\bibnamefont
  {Schnetz}},\ }\bibfield  {title} {\bibinfo {title} {The {Galois} coaction on
  {$\phi^4$} periods},\ }\href {https://doi.org/10.4310/CNTP.2017.v11.n3.a3}
  {\bibfield  {journal} {\bibinfo  {journal} {Commun. Num. Theor. Phys.}\
  }\textbf {\bibinfo {volume} {11}},\ \bibinfo {pages} {657} (\bibinfo {year}
  {2017})},\ \Eprint {https://arxiv.org/abs/1603.04289} {arXiv:1603.04289
  [hep-th]} \BibitemShut {NoStop}%
\bibitem [{\citenamefont {Brown}(2004)}]{Brown2004SV}%
  \BibitemOpen
  \bibfield  {author} {\bibinfo {author} {\bibfnamefont {F.~C.~S.}\
  \bibnamefont {Brown}},\ }\bibfield  {title} {\bibinfo {title}
  {Polylogarithmes multiples uniformes en une variable},\ }\href
  {https://doi.org/10.1016/j.crma.2004.02.001} {\bibfield  {journal} {\bibinfo
  {journal} {C. R. Math. Acad. Sci. Paris}\ }\textbf {\bibinfo {volume}
  {338}},\ \bibinfo {pages} {527} (\bibinfo {year} {2004})}\BibitemShut
  {NoStop}%
\bibitem [{\citenamefont {Brown}(2014)}]{BrownSVPeriods}%
  \BibitemOpen
  \bibfield  {author} {\bibinfo {author} {\bibfnamefont {F.}~\bibnamefont
  {Brown}},\ }\bibfield  {title} {\bibinfo {title} {Single-valued motivic
  periods and multiple zeta values},\ }\href
  {https://doi.org/10.1017/fms.2014.18} {\bibfield  {journal} {\bibinfo
  {journal} {Forum Math. Sigma}\ }\textbf {\bibinfo {volume} {2}},\ \bibinfo
  {pages} {e25} (\bibinfo {year} {2014})},\ \Eprint
  {https://arxiv.org/abs/1309.5309} {arXiv:1309.5309 [math.NT]} \BibitemShut
  {NoStop}%
\bibitem [{\citenamefont {Stieberger}(2014)}]{Stieberger2014SV}%
  \BibitemOpen
  \bibfield  {author} {\bibinfo {author} {\bibfnamefont {S.}~\bibnamefont
  {Stieberger}},\ }\bibfield  {title} {\bibinfo {title} {Closed superstring
  amplitudes, single-valued multiple zeta values and the {Deligne}
  associator},\ }\href {https://doi.org/10.1088/1751-8113/47/15/155401}
  {\bibfield  {journal} {\bibinfo  {journal} {J. Phys. A}\ }\textbf {\bibinfo
  {volume} {47}},\ \bibinfo {pages} {155401} (\bibinfo {year} {2014})},\
  \Eprint {https://arxiv.org/abs/1310.3259} {arXiv:1310.3259 [hep-th]}
  \BibitemShut {NoStop}%
\bibitem [{\citenamefont {Stieberger}\ and\ \citenamefont
  {Taylor}(2014)}]{StiebergerTaylor2014}%
  \BibitemOpen
  \bibfield  {author} {\bibinfo {author} {\bibfnamefont {S.}~\bibnamefont
  {Stieberger}}\ and\ \bibinfo {author} {\bibfnamefont {T.~R.}\ \bibnamefont
  {Taylor}},\ }\bibfield  {title} {\bibinfo {title} {Closed string amplitudes
  as single-valued open string amplitudes},\ }\href
  {https://doi.org/10.1016/j.nuclphysb.2014.02.005} {\bibfield  {journal}
  {\bibinfo  {journal} {Nucl. Phys. B}\ }\textbf {\bibinfo {volume} {881}},\
  \bibinfo {pages} {269} (\bibinfo {year} {2014})},\ \Eprint
  {https://arxiv.org/abs/1401.1218} {arXiv:1401.1218 [hep-th]} \BibitemShut
  {NoStop}%
\bibitem [{\citenamefont {Schlotterer}\ and\ \citenamefont
  {Schnetz}(2019)}]{SchlottererSchnetz2019}%
  \BibitemOpen
  \bibfield  {author} {\bibinfo {author} {\bibfnamefont {O.}~\bibnamefont
  {Schlotterer}}\ and\ \bibinfo {author} {\bibfnamefont {O.}~\bibnamefont
  {Schnetz}},\ }\bibfield  {title} {\bibinfo {title} {Closed strings as
  single-valued open strings: a genus-zero derivation},\ }\href
  {https://doi.org/10.1088/1751-8121/aaea14} {\bibfield  {journal} {\bibinfo
  {journal} {J. Phys. A}\ }\textbf {\bibinfo {volume} {52}},\ \bibinfo {pages}
  {045401} (\bibinfo {year} {2019})},\ \Eprint
  {https://arxiv.org/abs/1808.00713} {arXiv:1808.00713 [hep-th]} \BibitemShut
  {NoStop}%
\bibitem [{\citenamefont {Brown}\ and\ \citenamefont
  {Dupont}(2021{\natexlab{a}})}]{BrownDupont2021Superstring}%
  \BibitemOpen
  \bibfield  {author} {\bibinfo {author} {\bibfnamefont {F.}~\bibnamefont
  {Brown}}\ and\ \bibinfo {author} {\bibfnamefont {C.}~\bibnamefont {Dupont}},\
  }\bibfield  {title} {\bibinfo {title} {Single-valued integration and
  superstring amplitudes in genus zero},\ }\href
  {https://doi.org/10.1007/s00220-021-03969-4} {\bibfield  {journal} {\bibinfo
  {journal} {Commun. Math. Phys.}\ }\textbf {\bibinfo {volume} {382}},\
  \bibinfo {pages} {815} (\bibinfo {year} {2021}{\natexlab{a}})},\ \Eprint
  {https://arxiv.org/abs/1910.01107} {arXiv:1910.01107 [math.NT]} \BibitemShut
  {NoStop}%
\bibitem [{\citenamefont {Brown}\ and\ \citenamefont
  {Dupont}(2021{\natexlab{b}})}]{BrownDupont2021DoubleCopy}%
  \BibitemOpen
  \bibfield  {author} {\bibinfo {author} {\bibfnamefont {F.}~\bibnamefont
  {Brown}}\ and\ \bibinfo {author} {\bibfnamefont {C.}~\bibnamefont {Dupont}},\
  }\bibfield  {title} {\bibinfo {title} {Single-valued integration and double
  copy},\ }\href {https://doi.org/10.1515/crelle-2020-0042} {\bibfield
  {journal} {\bibinfo  {journal} {J. Reine Angew. Math.}\ }\textbf {\bibinfo
  {volume} {775}},\ \bibinfo {pages} {145} (\bibinfo {year}
  {2021}{\natexlab{b}})},\ \Eprint {https://arxiv.org/abs/1810.07682}
  {arXiv:1810.07682 [math.NT]} \BibitemShut {NoStop}%
\bibitem [{\citenamefont {Vanhove}\ and\ \citenamefont
  {Zerbini}(2022)}]{VanhoveZerbini2022}%
  \BibitemOpen
  \bibfield  {author} {\bibinfo {author} {\bibfnamefont {P.}~\bibnamefont
  {Vanhove}}\ and\ \bibinfo {author} {\bibfnamefont {F.}~\bibnamefont
  {Zerbini}},\ }\bibfield  {title} {\bibinfo {title} {Single-valued
  hyperlogarithms, correlation functions and closed string amplitudes},\ }\href
  {https://doi.org/10.4310/ATMP.2022.v26.n2.a5} {\bibfield  {journal} {\bibinfo
   {journal} {Adv. Theor. Math. Phys.}\ }\textbf {\bibinfo {volume} {26}},\
  \bibinfo {pages} {455} (\bibinfo {year} {2022})},\ \Eprint
  {https://arxiv.org/abs/1812.03018} {arXiv:1812.03018 [hep-th]} \BibitemShut
  {NoStop}%
\bibitem [{\citenamefont
  {G{\"u}rdo{\u{g}}an}(2021)}]{Gurdogan2021CosmicWheels}%
  \BibitemOpen
  \bibfield  {author} {\bibinfo {author} {\bibfnamefont {{\"O}.}~\bibnamefont
  {G{\"u}rdo{\u{g}}an}},\ }\bibfield  {title} {\bibinfo {title} {From
  integrability to the {Galois} coaction on {Feynman} periods},\ }\href
  {https://doi.org/10.1103/PhysRevD.103.L081703} {\bibfield  {journal}
  {\bibinfo  {journal} {Phys. Rev. D}\ }\textbf {\bibinfo {volume} {103}},\
  \bibinfo {pages} {L081703} (\bibinfo {year} {2021})},\ \Eprint
  {https://arxiv.org/abs/2011.04781} {arXiv:2011.04781 [hep-th]} \BibitemShut
  {NoStop}%
\bibitem [{\citenamefont {Alday}\ \emph {et~al.}(2022)\citenamefont {Alday},
  \citenamefont {Hansen},\ and\ \citenamefont {Silva}}]{Alday2022AdSVS}%
  \BibitemOpen
  \bibfield  {author} {\bibinfo {author} {\bibfnamefont {L.~F.}\ \bibnamefont
  {Alday}}, \bibinfo {author} {\bibfnamefont {T.}~\bibnamefont {Hansen}},\ and\
  \bibinfo {author} {\bibfnamefont {J.~A.}\ \bibnamefont {Silva}},\ }\bibfield
  {title} {\bibinfo {title} {{AdS} {Virasoro-Shapiro} from single-valued
  periods},\ }\href {https://doi.org/10.1007/JHEP12(2022)010} {\bibfield
  {journal} {\bibinfo  {journal} {JHEP}\ }\textbf {\bibinfo {volume}
  {2022}}\bibfield  {number} {\bibinfo  {number} { (12)},\ \bibinfo {pages}
  {010}},\ }\Eprint {https://arxiv.org/abs/2209.06223} {arXiv:2209.06223
  [hep-th]} \BibitemShut {NoStop}%
\bibitem [{\citenamefont {Marboe}\ and\ \citenamefont
  {Volin}(2015)}]{MarboeVolin2015}%
  \BibitemOpen
  \bibfield  {author} {\bibinfo {author} {\bibfnamefont {C.}~\bibnamefont
  {Marboe}}\ and\ \bibinfo {author} {\bibfnamefont {D.}~\bibnamefont {Volin}},\
  }\bibfield  {title} {\bibinfo {title} {Quantum spectral curve as a tool for a
  perturbative quantum field theory},\ }\href
  {https://doi.org/10.1016/j.nuclphysb.2015.08.021} {\bibfield  {journal}
  {\bibinfo  {journal} {Nucl. Phys. B}\ }\textbf {\bibinfo {volume} {899}},\
  \bibinfo {pages} {810} (\bibinfo {year} {2015})},\ \Eprint
  {https://arxiv.org/abs/1411.4758} {arXiv:1411.4758 [hep-th]} \BibitemShut
  {NoStop}%
\bibitem [{\citenamefont {Janik}\ and\ \citenamefont
  {Wosiek}(1999)}]{JanikWosiek1999Odderon}%
  \BibitemOpen
  \bibfield  {author} {\bibinfo {author} {\bibfnamefont {R.~A.}\ \bibnamefont
  {Janik}}\ and\ \bibinfo {author} {\bibfnamefont {J.}~\bibnamefont {Wosiek}},\
  }\bibfield  {title} {\bibinfo {title} {{A solution of the odderon problem}},\
  }\href {https://doi.org/10.1103/PhysRevLett.82.1092} {\bibfield  {journal}
  {\bibinfo  {journal} {Phys. Rev. Lett.}\ }\textbf {\bibinfo {volume} {82}},\
  \bibinfo {pages} {1092} (\bibinfo {year} {1999})},\ \Eprint
  {https://arxiv.org/abs/hep-th/9802100} {arXiv:hep-th/9802100} \BibitemShut
  {NoStop}%
\bibitem [{\citenamefont {Derkachov}\ \emph {et~al.}(2002)\citenamefont
  {Derkachov}, \citenamefont {Korchemsky}, \citenamefont {Kota{\'n}ski},\ and\
  \citenamefont {Manashov}}]{DerkachovKorchemskyKotanskiManashov2002}%
  \BibitemOpen
  \bibfield  {author} {\bibinfo {author} {\bibfnamefont {S.~E.}\ \bibnamefont
  {Derkachov}}, \bibinfo {author} {\bibfnamefont {G.~P.}\ \bibnamefont
  {Korchemsky}}, \bibinfo {author} {\bibfnamefont {J.}~\bibnamefont
  {Kota{\'n}ski}},\ and\ \bibinfo {author} {\bibfnamefont {A.~N.}\ \bibnamefont
  {Manashov}},\ }\bibfield  {title} {\bibinfo {title} {Noncompact {Heisenberg}
  spin magnets from high-energy {QCD}: {II}. {Quantization} conditions and
  energy spectrum},\ }\href {https://doi.org/10.1016/S0550-3213(02)00842-8}
  {\bibfield  {journal} {\bibinfo  {journal} {Nucl. Phys. B}\ }\textbf
  {\bibinfo {volume} {645}},\ \bibinfo {pages} {237} (\bibinfo {year}
  {2002})},\ \Eprint {https://arxiv.org/abs/hep-th/0204124}
  {arXiv:hep-th/0204124} \BibitemShut {NoStop}%
\bibitem [{\citenamefont {Ekhammar}\ \emph
  {et~al.}(2026{\natexlab{a}})\citenamefont {Ekhammar}, \citenamefont {Gromov},
  \citenamefont {Levkovich-Maslyuk},\ and\ \citenamefont
  {Ryan}}]{EkhammarEtAl2026FishnetSpectrum}%
  \BibitemOpen
  \bibfield  {author} {\bibinfo {author} {\bibfnamefont {S.}~\bibnamefont
  {Ekhammar}}, \bibinfo {author} {\bibfnamefont {N.}~\bibnamefont {Gromov}},
  \bibinfo {author} {\bibfnamefont {F.}~\bibnamefont {Levkovich-Maslyuk}},\
  and\ \bibinfo {author} {\bibfnamefont {P.}~\bibnamefont {Ryan}},\ }\bibfield
  {title} {\bibinfo {title} {Integrability and the spectrum of two-dimensional
  fishnet {CFT}},\ }\href {https://doi.org/10.1007/jhep10(2026)144} {\bibfield
  {journal} {\bibinfo  {journal} {JHEP}\ }\textbf {\bibinfo {volume}
  {2026}}\bibfield  {number} {\bibinfo  {number} { (10)},\ \bibinfo {pages}
  {144}},\ }\Eprint {https://arxiv.org/abs/2512.22996} {arXiv:2512.22996
  [hep-th]} \BibitemShut {NoStop}%
\bibitem [{\citenamefont {Bercini}\ \emph {et~al.}(2026)\citenamefont
  {Bercini}, \citenamefont {Ekhammar}, \citenamefont {Gromov},\ and\
  \citenamefont {Ryan}}]{BerciniEtAl2026Fishnets}%
  \BibitemOpen
  \bibfield  {author} {\bibinfo {author} {\bibfnamefont {C.}~\bibnamefont
  {Bercini}}, \bibinfo {author} {\bibfnamefont {S.}~\bibnamefont {Ekhammar}},
  \bibinfo {author} {\bibfnamefont {N.}~\bibnamefont {Gromov}},\ and\ \bibinfo
  {author} {\bibfnamefont {P.}~\bibnamefont {Ryan}},\ }\href@noop {} {\bibinfo
  {title} {Correlation functions from integrability: {2D} fishnets}} (\bibinfo
  {year} {2026}),\ \Eprint {https://arxiv.org/abs/2611.41892} {arXiv:2611.41892
  [hep-th]} \BibitemShut {NoStop}%
\bibitem [{\citenamefont {Basso}\ and\ \citenamefont
  {Zhong}(2019)}]{BassoZhong2019Vacuum}%
  \BibitemOpen
  \bibfield  {author} {\bibinfo {author} {\bibfnamefont {B.}~\bibnamefont
  {Basso}}\ and\ \bibinfo {author} {\bibfnamefont {D.-l.}\ \bibnamefont
  {Zhong}},\ }\bibfield  {title} {\bibinfo {title} {Continuum limit of fishnet
  graphs and {AdS} sigma model},\ }\href
  {https://doi.org/10.1007/jhep01(2019)002} {\bibfield  {journal} {\bibinfo
  {journal} {JHEP}\ }\textbf {\bibinfo {volume} {2019}}\bibfield  {number}
  {\bibinfo  {number} { (01)},\ \bibinfo {pages} {002}},\ }\Eprint
  {https://arxiv.org/abs/1806.04105} {arXiv:1806.04105 [hep-th]} \BibitemShut
  {NoStop}%
\bibitem [{\citenamefont {Panzer}(2015)}]{Panzer2015Hyperlogarithms}%
  \BibitemOpen
  \bibfield  {author} {\bibinfo {author} {\bibfnamefont {E.}~\bibnamefont
  {Panzer}},\ }\emph {\bibinfo {title} {Feynman integrals and
  hyperlogarithms}},\ \href {https://doi.org/10.18452/17157} {Ph.D. thesis},\
  \bibinfo  {school} {Humboldt-Universit{\"a}t zu Berlin} (\bibinfo {year}
  {2015}),\ \Eprint {https://arxiv.org/abs/1506.07243} {arXiv:1506.07243
  [math-ph]} \BibitemShut {NoStop}%
\bibitem [{\citenamefont {Kazakov}(2018)}]{Kazakov2018QSCReview}%
  \BibitemOpen
  \bibfield  {author} {\bibinfo {author} {\bibfnamefont {V.}~\bibnamefont
  {Kazakov}},\ }\bibfield  {title} {\bibinfo {title} {Quantum spectral curve of
  {$\gamma$}-twisted {$\mathcal{N}=4$} {SYM} theory and fishnet {CFT}},\ }\href
  {https://doi.org/10.1142/S0129055X1840010X} {\bibfield  {journal} {\bibinfo
  {journal} {Rev. Math. Phys.}\ }\textbf {\bibinfo {volume} {30}},\ \bibinfo
  {pages} {1840010} (\bibinfo {year} {2018})},\ \Eprint
  {https://arxiv.org/abs/1802.02160} {arXiv:1802.02160} \BibitemShut {NoStop}%
\bibitem [{\citenamefont {Gromov}\ \emph {et~al.}(2014)\citenamefont {Gromov},
  \citenamefont {Kazakov}, \citenamefont {Leurent},\ and\ \citenamefont
  {Volin}}]{GromovKazakovLeurentVolin2014}%
  \BibitemOpen
  \bibfield  {author} {\bibinfo {author} {\bibfnamefont {N.}~\bibnamefont
  {Gromov}}, \bibinfo {author} {\bibfnamefont {V.}~\bibnamefont {Kazakov}},
  \bibinfo {author} {\bibfnamefont {S.}~\bibnamefont {Leurent}},\ and\ \bibinfo
  {author} {\bibfnamefont {D.}~\bibnamefont {Volin}},\ }\bibfield  {title}
  {\bibinfo {title} {Quantum spectral curve for planar $\mathcal{N}=4$
  {Super-Yang--Mills} theory},\ }\href
  {https://doi.org/10.1103/PhysRevLett.112.011602} {\bibfield  {journal}
  {\bibinfo  {journal} {Phys. Rev. Lett.}\ }\textbf {\bibinfo {volume} {112}},\
  \bibinfo {pages} {011602} (\bibinfo {year} {2014})},\ \Eprint
  {https://arxiv.org/abs/1305.1939} {arXiv:1305.1939 [hep-th]} \BibitemShut
  {NoStop}%
\bibitem [{\citenamefont {Baxter}(1972)}]{Baxter1972}%
  \BibitemOpen
  \bibfield  {author} {\bibinfo {author} {\bibfnamefont {R.~J.}\ \bibnamefont
  {Baxter}},\ }\bibfield  {title} {\bibinfo {title} {Partition function of the
  eight-vertex lattice model},\ }\href
  {https://doi.org/10.1016/0003-4916(72)90335-1} {\bibfield  {journal}
  {\bibinfo  {journal} {Annals Phys.}\ }\textbf {\bibinfo {volume} {70}},\
  \bibinfo {pages} {193} (\bibinfo {year} {1972})}\BibitemShut {NoStop}%
\bibitem [{\citenamefont {Faddeev}\ and\ \citenamefont
  {Korchemsky}(1995)}]{FaddeevKorchemsky1995QCD}%
  \BibitemOpen
  \bibfield  {author} {\bibinfo {author} {\bibfnamefont {L.~D.}\ \bibnamefont
  {Faddeev}}\ and\ \bibinfo {author} {\bibfnamefont {G.~P.}\ \bibnamefont
  {Korchemsky}},\ }\bibfield  {title} {\bibinfo {title} {High energy {QCD} as a
  completely integrable model},\ }\href
  {https://doi.org/10.1016/0370-2693(94)01363-h} {\bibfield  {journal}
  {\bibinfo  {journal} {Phys. Lett. B}\ }\textbf {\bibinfo {volume} {342}},\
  \bibinfo {pages} {311} (\bibinfo {year} {1995})},\ \Eprint
  {https://arxiv.org/abs/hep-th/9404173} {arXiv:hep-th/9404173} \BibitemShut
  {NoStop}%
\bibitem [{\citenamefont {Cavagli{\`a}}\ \emph {et~al.}(2020)\citenamefont
  {Cavagli{\`a}}, \citenamefont {Grabner}, \citenamefont {Gromov},\ and\
  \citenamefont {Sever}}]{CavagliaGrabnerGromovSever2020Colour}%
  \BibitemOpen
  \bibfield  {author} {\bibinfo {author} {\bibfnamefont {A.}~\bibnamefont
  {Cavagli{\`a}}}, \bibinfo {author} {\bibfnamefont {D.}~\bibnamefont
  {Grabner}}, \bibinfo {author} {\bibfnamefont {N.}~\bibnamefont {Gromov}},\
  and\ \bibinfo {author} {\bibfnamefont {A.}~\bibnamefont {Sever}},\ }\bibfield
   {title} {\bibinfo {title} {Colour-twist operators. part {I}. spectrum and
  wave functions},\ }\href {https://doi.org/10.1007/jhep06(2020)092} {\bibfield
   {journal} {\bibinfo  {journal} {JHEP}\ }\textbf {\bibinfo {volume}
  {2020}}\bibfield  {number} {\bibinfo  {number} { (06)},\ \bibinfo {pages}
  {092}},\ }\Eprint {https://arxiv.org/abs/2001.07259} {arXiv:2001.07259
  [hep-th]} \BibitemShut {NoStop}%
\bibitem [{\citenamefont {Broedel}\ \emph {et~al.}(2014)\citenamefont
  {Broedel}, \citenamefont {Schlotterer}, \citenamefont {Stieberger},\ and\
  \citenamefont {Terasoma}}]{Broedel2014Drinfeld}%
  \BibitemOpen
  \bibfield  {author} {\bibinfo {author} {\bibfnamefont {J.}~\bibnamefont
  {Broedel}}, \bibinfo {author} {\bibfnamefont {O.}~\bibnamefont
  {Schlotterer}}, \bibinfo {author} {\bibfnamefont {S.}~\bibnamefont
  {Stieberger}},\ and\ \bibinfo {author} {\bibfnamefont {T.}~\bibnamefont
  {Terasoma}},\ }\bibfield  {title} {\bibinfo {title} {{All order
  $\alpha^{\prime}$-expansion of superstring trees from the Drinfeld
  associator}},\ }\href {https://doi.org/10.1103/PhysRevD.89.066014} {\bibfield
   {journal} {\bibinfo  {journal} {Phys. Rev. D}\ }\textbf {\bibinfo {volume}
  {89}},\ \bibinfo {pages} {066014} (\bibinfo {year} {2014})},\ \Eprint
  {https://arxiv.org/abs/1304.7304} {arXiv:1304.7304 [hep-th]} \BibitemShut
  {NoStop}%
\bibitem [{\citenamefont {Henn}\ \emph {et~al.}(2013)\citenamefont {Henn},
  \citenamefont {Smirnov},\ and\ \citenamefont
  {Smirnov}}]{HennSmirnovSmirnov2013}%
  \BibitemOpen
  \bibfield  {author} {\bibinfo {author} {\bibfnamefont {J.~M.}\ \bibnamefont
  {Henn}}, \bibinfo {author} {\bibfnamefont {A.~V.}\ \bibnamefont {Smirnov}},\
  and\ \bibinfo {author} {\bibfnamefont {V.~A.}\ \bibnamefont {Smirnov}},\
  }\bibfield  {title} {\bibinfo {title} {Analytic results for planar three-loop
  four-point integrals from a {Knizhnik--Zamolodchikov} equation},\ }\href
  {https://doi.org/10.1007/JHEP07(2013)128} {\bibfield  {journal} {\bibinfo
  {journal} {JHEP}\ }\textbf {\bibinfo {volume} {2013}}\bibfield  {number}
  {\bibinfo  {number} { (07)},\ \bibinfo {pages} {128}},\ }\Eprint
  {https://arxiv.org/abs/1306.2799} {arXiv:1306.2799 [hep-th]} \BibitemShut
  {NoStop}%
\bibitem [{\citenamefont {Claasen}\ \emph {et~al.}(2026)\citenamefont
  {Claasen}, \citenamefont {Doroudiani}, \citenamefont {Duhr}, \citenamefont
  {Kleinschmidt}, \citenamefont {Lippert}, \citenamefont {Schlotterer},\ and\
  \citenamefont {Sohnle}}]{Claasen2026LieAlgebra}%
  \BibitemOpen
  \bibfield  {author} {\bibinfo {author} {\bibfnamefont {E.}~\bibnamefont
  {Claasen}}, \bibinfo {author} {\bibfnamefont {M.}~\bibnamefont {Doroudiani}},
  \bibinfo {author} {\bibfnamefont {C.}~\bibnamefont {Duhr}}, \bibinfo {author}
  {\bibfnamefont {A.}~\bibnamefont {Kleinschmidt}}, \bibinfo {author}
  {\bibfnamefont {F.}~\bibnamefont {Lippert}}, \bibinfo {author} {\bibfnamefont
  {O.}~\bibnamefont {Schlotterer}},\ and\ \bibinfo {author} {\bibfnamefont
  {Y.}~\bibnamefont {Sohnle}},\ }\href@noop {} {\bibinfo {title} {Feynman
  integrals, coactions and {Lie}-algebra representations}} (\bibinfo {year}
  {2026}),\ \Eprint {https://arxiv.org/abs/2611.26679} {arXiv:2611.26679
  [hep-th]} \BibitemShut {NoStop}%
\bibitem [{\citenamefont {Knizhnik}\ and\ \citenamefont
  {Zamolodchikov}(1984)}]{Knizhnik1984KZ}%
  \BibitemOpen
  \bibfield  {author} {\bibinfo {author} {\bibfnamefont {V.~G.}\ \bibnamefont
  {Knizhnik}}\ and\ \bibinfo {author} {\bibfnamefont {A.~B.}\ \bibnamefont
  {Zamolodchikov}},\ }\bibfield  {title} {\bibinfo {title} {Current algebra and
  {Wess--Zumino} model in two dimensions},\ }\href
  {https://doi.org/10.1016/0550-3213(84)90374-2} {\bibfield  {journal}
  {\bibinfo  {journal} {Nucl. Phys. B}\ }\textbf {\bibinfo {volume} {247}},\
  \bibinfo {pages} {83} (\bibinfo {year} {1984})}\BibitemShut {NoStop}%
\bibitem [{\citenamefont {Drinfel'd}(1991)}]{Drinfeld1991}%
  \BibitemOpen
  \bibfield  {author} {\bibinfo {author} {\bibfnamefont {V.~G.}\ \bibnamefont
  {Drinfel'd}},\ }\bibfield  {title} {\bibinfo {title} {On quasitriangular
  quasi-{Hopf} algebras and a group closely connected with
  {$\mathrm{Gal}(\overline{\mathbb Q}/\mathbb Q)$}},\ }\href@noop {} {\bibfield
   {journal} {\bibinfo  {journal} {Leningrad Math. J.}\ }\textbf {\bibinfo
  {volume} {2}},\ \bibinfo {pages} {829} (\bibinfo {year} {1991})}\BibitemShut
  {NoStop}%
\bibitem [{\citenamefont {Le}\ and\ \citenamefont
  {Murakami}(1996)}]{LeMurakami1996Kauffman}%
  \BibitemOpen
  \bibfield  {author} {\bibinfo {author} {\bibfnamefont {T.~T.~Q.}\
  \bibnamefont {Le}}\ and\ \bibinfo {author} {\bibfnamefont {J.}~\bibnamefont
  {Murakami}},\ }\bibfield  {title} {\bibinfo {title} {Kontsevich's integral
  for the {Kauffman} polynomial},\ }\href
  {https://doi.org/10.1017/S0027763000005638} {\bibfield  {journal} {\bibinfo
  {journal} {Nagoya Math. J.}\ }\textbf {\bibinfo {volume} {142}},\ \bibinfo
  {pages} {39} (\bibinfo {year} {1996})}\BibitemShut {NoStop}%
\bibitem [{\citenamefont {Henn}(2013)}]{Henn2013Canonical}%
  \BibitemOpen
  \bibfield  {author} {\bibinfo {author} {\bibfnamefont {J.~M.}\ \bibnamefont
  {Henn}},\ }\bibfield  {title} {\bibinfo {title} {Multiloop integrals in
  dimensional regularization made simple},\ }\href
  {https://doi.org/10.1103/PhysRevLett.110.251601} {\bibfield  {journal}
  {\bibinfo  {journal} {Phys. Rev. Lett.}\ }\textbf {\bibinfo {volume} {110}},\
  \bibinfo {pages} {251601} (\bibinfo {year} {2013})},\ \Eprint
  {https://arxiv.org/abs/1304.1806} {arXiv:1304.1806 [hep-th]} \BibitemShut
  {NoStop}%
\bibitem [{\citenamefont {Leurent}\ and\ \citenamefont
  {Volin}(2013)}]{LeurentVolin2013}%
  \BibitemOpen
  \bibfield  {author} {\bibinfo {author} {\bibfnamefont {S.}~\bibnamefont
  {Leurent}}\ and\ \bibinfo {author} {\bibfnamefont {D.}~\bibnamefont
  {Volin}},\ }\bibfield  {title} {\bibinfo {title} {Multiple zeta functions and
  double wrapping in planar {N=4 SYM}},\ }\href
  {https://doi.org/10.1016/j.nuclphysb.2013.07.020} {\bibfield  {journal}
  {\bibinfo  {journal} {Nucl. Phys. B}\ }\textbf {\bibinfo {volume} {875}},\
  \bibinfo {pages} {757} (\bibinfo {year} {2013})},\ \Eprint
  {https://arxiv.org/abs/1302.1135} {arXiv:1302.1135 [hep-th]} \BibitemShut
  {NoStop}%
\bibitem [{\citenamefont {Kaneko}\ \emph {et~al.}(2021)\citenamefont {Kaneko},
  \citenamefont {Xu},\ and\ \citenamefont
  {Yamamoto}}]{KanekoXuYamamoto2021Hurwitz}%
  \BibitemOpen
  \bibfield  {author} {\bibinfo {author} {\bibfnamefont {M.}~\bibnamefont
  {Kaneko}}, \bibinfo {author} {\bibfnamefont {C.}~\bibnamefont {Xu}},\ and\
  \bibinfo {author} {\bibfnamefont {S.}~\bibnamefont {Yamamoto}},\ }\bibfield
  {title} {\bibinfo {title} {A generalized regularization theorem and
  {Kawashima}'s relation for multiple zeta values},\ }\href
  {https://doi.org/10.1016/j.jalgebra.2021.04.005} {\bibfield  {journal}
  {\bibinfo  {journal} {J. Algebra}\ }\textbf {\bibinfo {volume} {580}},\
  \bibinfo {pages} {247} (\bibinfo {year} {2021})},\ \Eprint
  {https://arxiv.org/abs/2011.14338} {arXiv:2011.14338 [math.NT]} \BibitemShut
  {NoStop}%
\bibitem [{\citenamefont {Watson}(1918)}]{Watson1918}%
  \BibitemOpen
  \bibfield  {author} {\bibinfo {author} {\bibfnamefont {G.~N.}\ \bibnamefont
  {Watson}},\ }\bibfield  {title} {\bibinfo {title} {The harmonic functions
  associated with the parabolic cylinder},\ }\href
  {https://doi.org/10.1112/plms/s2-17.1.116} {\bibfield  {journal} {\bibinfo
  {journal} {Proc. London Math. Soc.}\ }\textbf {\bibinfo {volume} {s2-17}},\
  \bibinfo {pages} {116} (\bibinfo {year} {1918})}\BibitemShut {NoStop}%
\bibitem [{DLM(2026)}]{DLMF}%
  \BibitemOpen
  \href@noop {} {\bibinfo {title} {{NIST Digital Library of Mathematical
  Functions}}},\ \bibinfo {howpublished} {\url{https://dlmf.nist.gov/}, Release
  1.2.8 of 2026-09-15, F.~W.~J. Olver, A.~B. {Olde Daalhuis}, D.~W. Lozier,
  B.~I. Schneider, R.~F. Boisvert, C.~W. Clark, B.~R. Miller, B.~V. Saunders,
  H.~S. Cohl and M.~A. McClain, eds.; accessed 15 September 2026} (\bibinfo
  {year} {2026})\BibitemShut {NoStop}%
\bibitem [{\citenamefont {Gromov}\ and\ \citenamefont
  {Sever}(2020)}]{GromovSever2020Holographic}%
  \BibitemOpen
  \bibfield  {author} {\bibinfo {author} {\bibfnamefont {N.}~\bibnamefont
  {Gromov}}\ and\ \bibinfo {author} {\bibfnamefont {A.}~\bibnamefont {Sever}},\
  }\bibfield  {title} {\bibinfo {title} {{The holographic dual of strongly
  $\gamma$-deformed $ \mathcal{N} $ = 4 SYM theory: derivation, generalization,
  integrability and discrete reparametrization symmetry}},\ }\href
  {https://doi.org/10.1007/JHEP02(2020)035} {\bibfield  {journal} {\bibinfo
  {journal} {JHEP}\ }\textbf {\bibinfo {volume} {2020}}\bibfield  {number}
  {\bibinfo  {number} { (02)},\ \bibinfo {pages} {035}},\ }\Eprint
  {https://arxiv.org/abs/1908.10379} {arXiv:1908.10379 [hep-th]} \BibitemShut
  {NoStop}%
\bibitem [{\citenamefont {Cavagli{\`a}}\ \emph {et~al.}(2021)\citenamefont
  {Cavagli{\`a}}, \citenamefont {Gromov},\ and\ \citenamefont
  {Levkovich-Maslyuk}}]{CavagliaGromovLevkovich2021Gluing}%
  \BibitemOpen
  \bibfield  {author} {\bibinfo {author} {\bibfnamefont {A.}~\bibnamefont
  {Cavagli{\`a}}}, \bibinfo {author} {\bibfnamefont {N.}~\bibnamefont
  {Gromov}},\ and\ \bibinfo {author} {\bibfnamefont {F.}~\bibnamefont
  {Levkovich-Maslyuk}},\ }\bibfield  {title} {\bibinfo {title} {Separation of
  variables in {AdS/CFT}: functional approach for the fishnet {CFT}},\ }\href
  {https://doi.org/10.1007/jhep06(2021)131} {\bibfield  {journal} {\bibinfo
  {journal} {JHEP}\ }\textbf {\bibinfo {volume} {2021}}\bibfield  {number}
  {\bibinfo  {number} { (06)},\ \bibinfo {pages} {131}},\ }\Eprint
  {https://arxiv.org/abs/2103.15800} {arXiv:2103.15800 [hep-th]} \BibitemShut
  {NoStop}%
\bibitem [{Note1()}]{Note1}%
  \BibitemOpen
  \bibinfo {note} {At $J=3$, where the Baxter equation factorises, there are
  two such $W$, a symmetric and an alternating one, and the conditions above
  hold for the symmetric one.}\BibitemShut {Stop}%
\bibitem [{\citenamefont {Frost}\ \emph {et~al.}(2024)\citenamefont {Frost},
  \citenamefont {Hidding}, \citenamefont {Kamlesh}, \citenamefont {Rodriguez},
  \citenamefont {Schlotterer},\ and\ \citenamefont
  {Verbeek}}]{Frost2024ZetaCoaction}%
  \BibitemOpen
  \bibfield  {author} {\bibinfo {author} {\bibfnamefont {H.}~\bibnamefont
  {Frost}}, \bibinfo {author} {\bibfnamefont {M.}~\bibnamefont {Hidding}},
  \bibinfo {author} {\bibfnamefont {D.}~\bibnamefont {Kamlesh}}, \bibinfo
  {author} {\bibfnamefont {C.}~\bibnamefont {Rodriguez}}, \bibinfo {author}
  {\bibfnamefont {O.}~\bibnamefont {Schlotterer}},\ and\ \bibinfo {author}
  {\bibfnamefont {B.}~\bibnamefont {Verbeek}},\ }\bibfield  {title} {\bibinfo
  {title} {Motivic coaction and single-valued map of polylogarithms from zeta
  generators},\ }\href {https://doi.org/10.1088/1751-8121/ad5edf} {\bibfield
  {journal} {\bibinfo  {journal} {J. Phys. A}\ }\textbf {\bibinfo {volume}
  {57}},\ \bibinfo {pages} {31LT01} (\bibinfo {year} {2024})},\ \Eprint
  {https://arxiv.org/abs/2312.00697} {arXiv:2312.00697 [hep-th]} \BibitemShut
  {NoStop}%
\bibitem [{\citenamefont {Dorigoni}\ \emph {et~al.}(2026)\citenamefont
  {Dorigoni}, \citenamefont {Doroudiani}, \citenamefont {Drewitt},
  \citenamefont {Hidding}, \citenamefont {Kleinschmidt}, \citenamefont
  {Schlotterer}, \citenamefont {Schneps},\ and\ \citenamefont
  {Verbeek}}]{Dorigoni2026ZetaGenerators}%
  \BibitemOpen
  \bibfield  {author} {\bibinfo {author} {\bibfnamefont {D.}~\bibnamefont
  {Dorigoni}}, \bibinfo {author} {\bibfnamefont {M.}~\bibnamefont
  {Doroudiani}}, \bibinfo {author} {\bibfnamefont {J.}~\bibnamefont {Drewitt}},
  \bibinfo {author} {\bibfnamefont {M.}~\bibnamefont {Hidding}}, \bibinfo
  {author} {\bibfnamefont {A.}~\bibnamefont {Kleinschmidt}}, \bibinfo {author}
  {\bibfnamefont {O.}~\bibnamefont {Schlotterer}}, \bibinfo {author}
  {\bibfnamefont {L.}~\bibnamefont {Schneps}},\ and\ \bibinfo {author}
  {\bibfnamefont {B.}~\bibnamefont {Verbeek}},\ }\bibfield  {title} {\bibinfo
  {title} {Canonicalizing zeta generators: genus zero and genus one},\ }\href
  {https://doi.org/10.1007/s00220-025-05489-x} {\bibfield  {journal} {\bibinfo
  {journal} {Commun. Math. Phys.}\ }\textbf {\bibinfo {volume} {407}},\
  \bibinfo {pages} {12} (\bibinfo {year} {2026})},\ \Eprint
  {https://arxiv.org/abs/2406.05099} {arXiv:2406.05099 [math.QA]} \BibitemShut
  {NoStop}%
\bibitem [{\citenamefont {Frost}\ \emph {et~al.}(2026)\citenamefont {Frost},
  \citenamefont {Hidding}, \citenamefont {Kamlesh}, \citenamefont {Rodriguez},
  \citenamefont {Schlotterer},\ and\ \citenamefont
  {Verbeek}}]{Frost2026ZetaCoaction}%
  \BibitemOpen
  \bibfield  {author} {\bibinfo {author} {\bibfnamefont {H.}~\bibnamefont
  {Frost}}, \bibinfo {author} {\bibfnamefont {M.}~\bibnamefont {Hidding}},
  \bibinfo {author} {\bibfnamefont {D.}~\bibnamefont {Kamlesh}}, \bibinfo
  {author} {\bibfnamefont {C.}~\bibnamefont {Rodriguez}}, \bibinfo {author}
  {\bibfnamefont {O.}~\bibnamefont {Schlotterer}},\ and\ \bibinfo {author}
  {\bibfnamefont {B.}~\bibnamefont {Verbeek}},\ }\bibfield  {title} {\bibinfo
  {title} {Deriving motivic coactions and single-valued maps at genus zero from
  zeta generators},\ }\href {https://doi.org/10.4310/cntp.260606020438}
  {\bibfield  {journal} {\bibinfo  {journal} {Commun. Num. Theor. Phys.}\
  }\textbf {\bibinfo {volume} {20}},\ \bibinfo {pages} {391} (\bibinfo {year}
  {2026})},\ \Eprint {https://arxiv.org/abs/2503.02096} {arXiv:2503.02096
  [hep-th]} \BibitemShut {NoStop}%
\bibitem [{\citenamefont {Ekhammar}\ \emph
  {et~al.}(2026{\natexlab{b}})\citenamefont {Ekhammar}, \citenamefont
  {Georgoudis},\ and\ \citenamefont {Gromov}}]{Ekhammar2026StructureConstants}%
  \BibitemOpen
  \bibfield  {author} {\bibinfo {author} {\bibfnamefont {S.}~\bibnamefont
  {Ekhammar}}, \bibinfo {author} {\bibfnamefont {A.}~\bibnamefont
  {Georgoudis}},\ and\ \bibinfo {author} {\bibfnamefont {N.}~\bibnamefont
  {Gromov}},\ }\href@noop {} {\bibinfo {title} {{Structure Constants of Planar
  N=4 SYM at Any Coupling}}} (\bibinfo {year} {2026}{\natexlab{b}}),\ \Eprint
  {https://arxiv.org/abs/2611.21843} {arXiv:2611.21843 [hep-th]} \BibitemShut
  {NoStop}%
\bibitem [{\citenamefont {Lee}(2015)}]{Lee2015Reducing}%
  \BibitemOpen
  \bibfield  {author} {\bibinfo {author} {\bibfnamefont {R.~N.}\ \bibnamefont
  {Lee}},\ }\bibfield  {title} {\bibinfo {title} {Reducing differential
  equations for multiloop master integrals},\ }\href
  {https://doi.org/10.1007/jhep04(2015)108} {\bibfield  {journal} {\bibinfo
  {journal} {JHEP}\ }\textbf {\bibinfo {volume} {2015}}\bibfield  {number}
  {\bibinfo  {number} { (04)},\ \bibinfo {pages} {108}},\ }\Eprint
  {https://arxiv.org/abs/1411.0911} {arXiv:1411.0911 [hep-ph]} \BibitemShut
  {NoStop}%
\bibitem [{\citenamefont {Lee}\ and\ \citenamefont
  {Pomeransky}(2017)}]{LeePomeransky2017Fuchsian}%
  \BibitemOpen
  \bibfield  {author} {\bibinfo {author} {\bibfnamefont {R.~N.}\ \bibnamefont
  {Lee}}\ and\ \bibinfo {author} {\bibfnamefont {A.~A.}\ \bibnamefont
  {Pomeransky}},\ }\href@noop {} {\bibinfo {title} {Normalized {Fuchsian} form
  on {Riemann} sphere and differential equations for multiloop integrals}}
  (\bibinfo {year} {2017}),\ \Eprint {https://arxiv.org/abs/1707.07856}
  {arXiv:1707.07856 [hep-th]} \BibitemShut {NoStop}%
\bibitem [{\citenamefont {Bl{\"u}mlein}\ \emph {et~al.}(2010)\citenamefont
  {Bl{\"u}mlein}, \citenamefont {Broadhurst},\ and\ \citenamefont
  {Vermaseren}}]{Blumlein2010DataMine}%
  \BibitemOpen
  \bibfield  {author} {\bibinfo {author} {\bibfnamefont {J.}~\bibnamefont
  {Bl{\"u}mlein}}, \bibinfo {author} {\bibfnamefont {D.~J.}\ \bibnamefont
  {Broadhurst}},\ and\ \bibinfo {author} {\bibfnamefont {J.~A.~M.}\
  \bibnamefont {Vermaseren}},\ }\bibfield  {title} {\bibinfo {title} {The
  {Multiple Zeta Value} data mine},\ }\href
  {https://doi.org/10.1016/j.cpc.2009.11.007} {\bibfield  {journal} {\bibinfo
  {journal} {Comput. Phys. Commun.}\ }\textbf {\bibinfo {volume} {181}},\
  \bibinfo {pages} {582} (\bibinfo {year} {2010})},\ \Eprint
  {https://arxiv.org/abs/0907.2557} {arXiv:0907.2557} \BibitemShut {NoStop}%
\bibitem [{\citenamefont {Schnetz}(2020)}]{Schnetz2020HyperlogProcedures}%
  \BibitemOpen
  \bibfield  {author} {\bibinfo {author} {\bibfnamefont {O.}~\bibnamefont
  {Schnetz}},\ }\href {https://www.math.fau.de/oliver-schnetz/} {\bibinfo
  {title} {{HyperlogProcedures}}} (\bibinfo {year} {2020}),\ \bibinfo {note}
  {maple package, version 0.5}\BibitemShut {NoStop}%
\bibitem [{\citenamefont {Broadhurst}(1985)}]{Broadhurst1985Wheels}%
  \BibitemOpen
  \bibfield  {author} {\bibinfo {author} {\bibfnamefont {D.~J.}\ \bibnamefont
  {Broadhurst}},\ }\bibfield  {title} {\bibinfo {title} {Evaluation of a class
  of {Feynman} diagrams for all numbers of loops and dimensions},\ }\href
  {https://doi.org/10.1016/0370-2693(85)90340-5} {\bibfield  {journal}
  {\bibinfo  {journal} {Phys. Lett. B}\ }\textbf {\bibinfo {volume} {164}},\
  \bibinfo {pages} {356} (\bibinfo {year} {1985})}\BibitemShut {NoStop}%
\bibitem [{\citenamefont {Ahn}\ \emph {et~al.}(2011)\citenamefont {Ahn},
  \citenamefont {Bajnok}, \citenamefont {Bombardelli},\ and\ \citenamefont
  {Nepomechie}}]{AhnBajnokBombardelliNepomechie2011}%
  \BibitemOpen
  \bibfield  {author} {\bibinfo {author} {\bibfnamefont {C.}~\bibnamefont
  {Ahn}}, \bibinfo {author} {\bibfnamefont {Z.}~\bibnamefont {Bajnok}},
  \bibinfo {author} {\bibfnamefont {D.}~\bibnamefont {Bombardelli}},\ and\
  \bibinfo {author} {\bibfnamefont {R.~I.}\ \bibnamefont {Nepomechie}},\
  }\bibfield  {title} {\bibinfo {title} {{TBA}, {NLO} {L\"uscher} correction,
  and double wrapping in twisted {AdS/CFT}},\ }\href
  {https://doi.org/10.1007/JHEP12(2011)059} {\bibfield  {journal} {\bibinfo
  {journal} {JHEP}\ }\textbf {\bibinfo {volume} {2011}}\bibfield  {number}
  {\bibinfo  {number} { (12)},\ \bibinfo {pages} {059}},\ }\Eprint
  {https://arxiv.org/abs/1108.4914} {arXiv:1108.4914 [hep-th]} \BibitemShut
  {NoStop}%
\end{thebibliography}%

\section*{End Matter}\appendix
\section{Relating \texorpdfstring{$\psi(u)$}{ψ(u)} and \texorpdfstring{$\psi(-u)$}{ψ(−u)} using monodromies}
\begin{figure}
  \centering
  \resizebox{\columnwidth}{!}{%
\begin{tikzpicture}[scale=0.82,
    lab/.style={font=\scriptsize},
    ar/.style={-{Stealth[length=2mm]}},
    pt/.style={circle,fill,inner sep=1.1pt}]
  \def\R{4.4}\def\a{-1.2}\def\b{0.6}\def\d{0.3}\def\rr{0.45}
  \pgfmathsetmacro{\tz}{asin(\d/\R)}\pgfmathsetmacro{\xe}{\R*cos(\tz)}
  \pgfmathsetmacro{\ph}{asin(\d/\rr)}\pgfmathsetmacro{\hc}{sqrt(\rr*\rr-\d*\d)}
  \draw[-{Latex},gray,thick] (-4.9,0) -- (5.3,0) node[anchor=north east,yshift=-1pt,black,lab] {$\mathrm{Re}\,\omb$};
  \draw[very thick,red] (-\R,0) -- (\a,0);
  \draw[very thick,red,ar] (-3.9,0) -- (-3.7,0);
  \draw[very thick,blue] (\a,0) -- (\b,0);
  \node[font=\tiny,red,fill=white,inner sep=0.3pt] at (-2.6,0) {$\int_{-\infty}^{0}$};
  \node[font=\tiny,blue,fill=white,inner sep=0.3pt] at (-0.3,0) {$\int_{0}^{1}$};
  \node[pt] at (\a,0) {}; \node[pt] at (\b,0) {};
  \node[font=\tiny] at (\a,-0.2) {$0$}; \node[font=\tiny] at (\b,-0.2) {$1$};
  \foreach \s in {1,-1}{
    \draw[thin] (-\xe,\s*\d) -- (\a-\hc,\s*\d)
       arc[start angle=\s*(180-\ph),end angle=\s*\ph,radius=\rr] -- (\b-\hc,\s*\d)
       arc[start angle=\s*(180-\ph),end angle=\s*\ph,radius=\rr] -- (\xe,\s*\d);
    \draw[thin,ar] (\xe,\s*\d) arc[start angle=\s*\tz,end angle=\s*(\tz+9),radius=\R];
    \draw[thin,ar] ({\R*cos(180-\tz-9)},{\s*\R*sin(180-\tz-9)}) arc[start angle=\s*(180-\tz-9),end angle=\s*(180-\tz),radius=\R];
    \foreach \t in {11.5,13.5,15.5} {
      \fill ({\R*cos(\s*(\tz+\t))},{\R*sin(\s*(\tz+\t))}) circle[radius=0.025];
      \fill ({\R*cos(180-\s*(\tz+\t))},{\R*sin(\s*(\tz+\t))}) circle[radius=0.025]; }
    \draw[thin,ar] (-3.5,\s*\d) -- (-3.4,\s*\d);
    \draw[thin,ar] (1.75,\s*\d) -- (1.85,\s*\d);
  }
  \node[lab,above=1pt] at (-2.9,\d) {$\tilde\Psi\,e^{+i\pi M_0}$};
  \node[lab,above=1pt] at (-0.3,\d) {$\Psi$};
  \node[lab,above=1pt] at (2.75,\d) {$e^{-\pi u}\,\tilde\Psi_1\,e^{-i\pi M_1}\Phi$};
  \node[lab,below=2pt] at (-2.9,-\d) {$\tilde\Psi\,e^{-i\pi M_0}$};
  \node[lab,below=2pt] at (-0.3,-\d) {$\Psi$};
  \node[lab,below=2pt] at (2.75,-\d) {$e^{+\pi u}\,\tilde\Psi_1\,e^{+i\pi M_1}\Phi$};
\end{tikzpicture}%
}
  \caption{Contours used to relate $\psi(-u)$ to $\psi(u)$. Blue: the integral over $(0,1)$ defining $\psi(u)$. Red: the integral over $(-\infty,0)$, which gives $\psi(-u)$ after the substitution $\omb\to \omb/(\omb-1)$. Black: the real axis indented above $0$ and $1$ and closed in the upper half plane (drawn just above the axis), or indented below and closed in the lower half plane (drawn just below); the arcs at infinity are drawn as stubs. Each black segment is labelled by the branch of $(1-\omb)^{-iu}\omb^{-2}\Psi$ reached from $(0,1)$, where $\tilde\Psi$ and $\tilde\Psi_1$ are the solutions normalised at $0$ along the negative axis and at $1$ along $(1,\infty)$.}
  \label{fig:contour}
\end{figure}
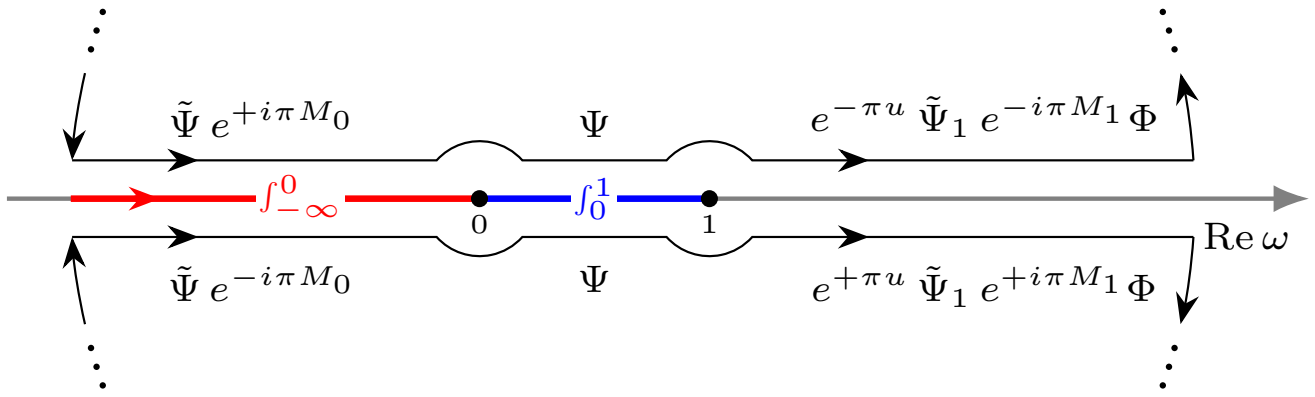

To derive the expression (\ref{eq:psiminusuid}) we will consider the integrals of various analytic continuations of $\Psi$ on contours that are depicted in Figure \ref{fig:contour}, along with the values of the analytic continuations on each segment.

The solution that we denote as $\Psi(\omb)$ is defined on $[0,1]$ and is normalised at $\omb=0$, meaning it has the form $\Psi(\omb)=H_0(\omb) \omb^{M_0}$ with $H_0$ regular near $\omb=0$. Also recall that, similarly, the solution $\Psi(\omb)\Phi^{-1}=H_1(\omb)(1-\omb)^{M_1}$ is regular at $\omb=1$. The integrands on other segments of the two closed contours are defined through analytic continuation starting from $[0,1]$ and avoiding the branch points at 0 and 1.  The continuations above and below the real axis for $\omb <0$ and $\omb >1$ are related by monodromy operators $U_0=e^{2 \pi i M_0}$ and $U_1=\Phi^{-1}e^{2 \pi i M_1}\Phi$, respectively. Moreover we define the functions $\tilde\Psi(\omb)= H_0(\omb)(-\omb)^{M_0}$ and $\tilde\Psi_1(\omb)= H_1(\omb)(\omb-1)^{M_1}$ which are real for $\omb<0$ and $\omb>1$, respectively. These are used to express the analytic continuations of $\Psi$.

Consider the contour integral along the closed contours on the upper half plane:
\begin{multline}
     \int_{-\infty}^0 \d \omb \frac{(1-\omb)^{-i u}}{\omb^2}\tilde \Psi e^{i \pi M_0}+\int_0^1 \d \omb \frac{(1-\omb)^{-i u}}{\omb^2} \Psi\\
       +\int_1^\infty \d \omb \frac{(\omb-1)^{-i u}}{\omb^2} e^{-\pi u} \tilde\Psi_1 e^{-i \pi M_1}\Phi = 0,
\end{multline}
which is identically zero due to the absence of poles away from the real axis. Similarly we have a second, analogous identity coming from the contour integral on the lower half plane where $e^{-\pi u}$, $U_0$, and $U_1$ are replaced by their inverses. By multiplying the identity on the upper half plane by $e^{2\pi u}U_1$ from the right and subtracting the one on the lower half plane, we can eliminate the integrals on $[1,\infty)$ and write
\begin{multline}
  \int_{-\infty}^0 \d \omb \frac{(1-\omb)^{-i u}}{\omb^2}\tilde \Psi(\omega) U_0^{-1/2}\left(1- U_0e^{2\pi u}U_1\right)\\
  + \psi(u)(1-e^{2\pi u}U_1) = 0.
  \label{eq:stepone}
\end{multline}
Finally, by the definition~(\ref{eq:sconjugate}) of the operator $S$, the function $S\,\Psi\bigl(\frac{\omb}{\omb-1}\bigr)$ solves the KZ equation, and near $\omb=0$ it behaves as $(-\omb)^{M_0}S$. Hence we have the relation
\begin{equation}
  \Psi\left(\frac{\omb}{\omb-1}\right)=S^{-1}\,\tilde\Psi(\omb)\,S\,,
  \label{eq:reflectPsi}
\end{equation}
so that (\ref{eq:psiminusudef}) becomes
\begin{equation}
  \psi(-u)=S^{-1}\left(\int_{-\infty}^0\! \d \omb\,  \frac{(1-\omb)^{-iu}}{\omb^2}\,\tilde\Psi(\omb)\right)S\,.
\end{equation}
This relates the integral in the first term of (\ref{eq:stepone}) to $\psi(-u)$. The first row $e_1^T$, which holds the densities, is an eigenvector of $S$, and we normalise $S$ so that $e_1^TS=e_1^T$. Solving (\ref{eq:stepone}) for the integral and taking the first row gives us the identity (\ref{eq:psiminusuid}).

\section{Equivalence of the quantisation conditions and the existence of \texorpdfstring{$R$}{R}}
Here we construct $R$ from the quantisation conditions~(\ref{eq:quantOmega}). The main step is the relation~(\ref{eq:KOmega:old}) between $\Omega$ and $\Omega^T$.

We start from the Casoratian, the discrete analogue of the Wronskian,
\begin{equation}
 \mathcal C(f,g)=\sum_{0\leq k<n\leq2}\Bigl(\mathcal P_n\bigl(f\,g^{[2n]}-f^{[2n]}g\bigr)\Bigr)^{[-2k]},
\end{equation}
with the $\mathcal P_n$ of Eq.~(\ref{eq:baxterfde}). It is antisymmetric, and since $\mathcal P_{-n}=\mathcal P_n^{[-2n]}$ it is $i$-periodic in $u$ when $f$ and $g$ solve the Baxter FDE. For two physical solutions, which are holomorphic in the upper half plane and grow at most polynomially in $u$, it is constant, and we define $C_{ij}=\mathcal C(q_i,q_j)$. The invariance of the FDE under $u\to-u$ implies
\begin{equation}
 \mathcal C\bigl(q_i(-u),q_j(-u)\bigr)=(-1)^{J+1}\,C_{ij}.
\end{equation}
Inserting $q_i(-u)=\Omega_i{}^jq_j(u)$ and reflecting twice gives
\begin{equation}
 \Omega C\Omega^T=(-1)^{J+1}C,\qquad \Omega(-u)\,\Omega(u)=\mathds 1.
 \label{eq:OGO:old}
\end{equation}

We also use the following properties of $\Omega$, which follow from the Baxter FDE. Its entries are $i$-periodic with poles of order at most $J$ at $u\in i\mathbb Z$~\cite[Eq.~(6.19)]{GromovSever2020Holographic}, and are therefore polynomials of degree at most $J$ in $t=\cot(- i \pi u)$. The physical solutions admit expansions $u^{\alpha_j}(1+\mathcal O(u^{-2}))$ in even powers of $1/u$~\cite{Gromov2018Fishnet}, with the exponents $\alpha_j$ given in Eq.~(\ref{eq:table}), so that $\Omega=\operatorname{diag}(e^{\pm i\pi\alpha_j})$ at $t=\pm i$, i.e.\ for $u\to\pm\infty$. Finally, at zero coupling $\Omega_{11}$ is a non-zero constant, $\Omega_{13}$ and $\Omega_{14}$ have degrees $J-1$ and $J-2$, and $\Omega_{13}/(1+t^2)$ and $\Omega_{14}/(1+t^2)$ have no common zero.

At $t=\pm i$ the first identity in Eq.~(\ref{eq:OGO:old}) implies that only $C_{14}=-C_{41}$ and $C_{32}=-C_{23}$ are non-zero. We rescale $q_4$ and $q_2$ such that $C=E_{14}-E_{41}+E_{32}-E_{23}$. Therefore, by using the quantisation conditions, we have
\begin{equation}
 \Omega_{11}\Omega_{24}=-\Omega_{22}\Omega_{13},\quad \Omega_{24}(t)=(-1)^{J+1}\,\Omega_{13}(-t),
\end{equation}
and hence
\begin{multline}
 \Omega_{11}(t)\bigl[(-1)^{J+1}\,\Omega_{13}(-t)-\Omega_{13}(t)\bigr]\\
 =-\Omega_{13}(t)\bigl(\Omega_{11}(t)+\Omega_{22}(t)\bigr).
\end{multline}
Suppose that $\Omega_{11}+\Omega_{22}$ is non-zero, and consider the lowest order in the coupling at which this happens. At this order the left-hand side, divided by $1+t^2$, is a polynomial of degree at most $J-2$, whereas $\Omega_{13}/(1+t^2)$ has degree $J-3$, as at zero coupling. Therefore $\Omega_{11}+\Omega_{22}$ is at most linear in $t$, and since it vanishes at $t=\pm i$, where $\alpha_1-\alpha_2=1$, it vanishes identically, contrary to the assumption. We conclude that
\begin{equation}
 \begin{gathered}
  \Omega_{22}=-\Omega_{11},\qquad\Omega_{44}=-\Omega_{33},\\
  \Omega_{31}=\Omega_{42},\qquad \Omega_{14}\Omega_{31}=\Omega_{13}\Omega_{32}.
 \end{gathered}
\end{equation}
As $\Omega_{13}/(1+t^2)$ has degree $J-3$ and no common zero with $\Omega_{14}/(1+t^2)$, the last relation implies that it divides $\Omega_{42}/(1+t^2)$, which has degree at most $J-3$. Consequently, with a constant $r$,
\begin{equation}
 \Omega_{42}=r\,\Omega_{13},\qquad \Omega_{32}=r\,\Omega_{14},\qquad \Omega_{41}=r\,\Omega_{23}.
\end{equation}
Together with the quantisation conditions, these relations are equivalent to
\begin{equation}
 K\Omega=-\Omega^TK,\qquad K=E_{34}+E_{43}-r\,(E_{12}+E_{21}).
 \label{eq:KOmega:old}
\end{equation}
A relation of this kind between $\Omega$ and $\Omega^T$ was found for the twisted four-dimensional fishnet in~\cite{CavagliaGrabnerGromovSever2020Colour,CavagliaGromovLevkovich2021Gluing}, in a different basis of solutions.

We define $R^{-1}$ through the bilinear form $R^{-1}(x,y)=x^TR^{-1}y$ on the solutions, and take its restriction $R_0$ to $V_0$ to be
\begin{equation}
 R_0^{-1}=-(e^{i\pi M_0}S)^{-1}(U_0-\mathds 1)K^{-1}.
\end{equation}
Since $v_1,v_2$ and $v_3,v_4$ have equal $M_0$ eigenvalues, $U_0$ commutes with $K$, which only mixes $v_1$ with $v_2$ and $v_3$ with $v_4$. Inserting Eq.~(\ref{eq:OmegaW}) into Eq.~(\ref{eq:KOmega:old}) and comparing powers of $e^{2\pi u}$ then shows that $R_0^{-1}$ and $R_0^{-1}PU_1^n$ are antisymmetric for all $n$. The definition
\begin{equation}
 R^{-1}(U_1^mv,U_1^nw)=v^TR_0^{-1}PU_1^{m+n}w,\quad v,w\in V_0,
 \label{eq:Bdef:old}
\end{equation}
therefore extends $R^{-1}$ to an antisymmetric form on all solutions, which satisfies $U_i^TR^{-1}=R^{-1}U_i$, i.e.\ Eq.~(\ref{eq:Bselfadj}). Since $U_0^TR^{-1}=R^{-1}U_0$, this form only pairs solutions with equal eigenvalues of $U_0$, and by antisymmetry it pairs $v_1$ only with $v_2$ and $v_3$ only with $v_4$. As $W$ instead pairs $v_1$ with $v_4$ and $v_2$ with $v_3$, as stated after Eq.~(\ref{eq:Kdef}), both $R^{-1}(x,v_3)$ and $W(x,v_1)$ are non-zero only for $x=v_4$, and both $R^{-1}(x,v_2)$ and $W(x,v_4)$ only for $x=v_1$, which proves Eq.~(\ref{eq:Rpairs}). Conversely, the existence of such an $R$ implies the quantisation conditions.
\onecolumngrid
\clearpage
\setcounter{equation}{0}
\renewcommand{\theequation}{S\arabic{equation}}
\section*{Supplemental Material}

\subsection*{KZ residue matrices for any \texorpdfstring{$J$}{J}}
We obtain $M_0$ and $M_1$ by writing the Mellin-transformed Baxter FDE as a first-order system and changing its basis until all its poles are simple. Under the Mellin transform~(\ref{eq:mellinq}), a factor of $u$ acts on $(1-\omb)\omb^{-2}Q$ as $-i\vartheta$, with $\vartheta=(\omb-1)\partial_{\omb}$, and a shift $u\to u+in$ multiplies it by $(1-\omb)^n$. Multiplying the FDE~\eqref{eq:baxterfde} by $u^J$ removes the negative powers of $u$ in $\mathcal P_0$, and we obtain an ODE of order $2J$,
\begin{equation}
 (\vartheta^J\mathcal M_J+\mathcal R_J)\left(\frac{(1-\omb)}{\omb^2}Q\right)=0.
\end{equation}
Here $\mathcal M_J$ comes from the terms of the FDE with non-negative powers of $u$, and $\mathcal R_J$ from the negative powers in $\mathcal P_0$. The latter is therefore a polynomial in $\vartheta$ of degree below $J$ with constant coefficients. We collect the $2J$ functions $\vartheta^kQ$ and $\vartheta^k\mathcal M_J\bigl((1-\omb)\omb^{-2}Q\bigr)$, $k=0,\ldots,J-1$, in a column $Y$ with $\d Y=AY$. The connection $A$ has simple poles at $\omb=1$ and $\infty$, with residues $\mathcal N$ and $-\mathcal N$, where $\mathcal N=\sum_{i=1}^{J-1}(E_{i,i+1}+E_{J+i,J+i+1})$, but its pole at $\omb=0$ is of higher order.

Near $\omb=0$ we therefore work with the column $\widehat Y$ of the derivatives $(\omb\partial_{\omb})^kQ$, $k=0,\ldots,2J-1$, whose connection has a simple pole there. The eigenvalues of its residue are the exponents $a$ of the solutions $Q\sim\omb^a$. With $\epsilon=(J-\Delta)/2$ they are
\begin{equation}
 2,\ldots,2J-3,\qquad\epsilon,\quad1+\epsilon,\quad J-2-\epsilon,\quad J-1-\epsilon.
\end{equation}
At zero coupling, $\epsilon=0$, all of them except one are non-zero integers, so the residue is not nilpotent. We therefore lower the exponents to $0$ and $\pm\epsilon$ by repeating the replacement~\cite{Lee2015Reducing}
\begin{equation}
 \widehat Y\to(\mathds 1-\Pi)\,\widehat Y+\omb^{-1}\,\Pi\,\widehat Y,
\end{equation}
where $\Pi$ projects onto the eigenvectors of the residue whose eigenvalues are positive integers at $\epsilon=0$. Each replacement lowers these eigenvalues by one, leaves the others unchanged and keeps the pole simple. After the last one the column is $LY$, where the matrix $L$ has poles of order at most $\ell$ at $\omb=0$.

To make all three poles simple at once, we take $\Psi=BY$ with
\begin{equation}
 B=\mathds 1+\sum_{k=1}^{\ell}B_k\,\omb^{-k},
 \label{eq:exact-gauge}
\end{equation}
which is regular at $\omb=1$ and $\infty$. We fix the constant matrices $B_k$ by the finite linear system that makes $BL^{-1}$ regular at $\omb=0$~\cite{LeePomeransky2017Fuchsian}. Then $\Psi=(BL^{-1})\,LY$ has a simple pole at $\omb=0$ as well, and the residues follow from
\begin{equation}
 (\d B+BA)B^{-1}=M_0\,\dlog \omb+M_1\,\dlog(\omb-1).
\end{equation}
They are rational in the charges and the coupling, and the eigenvalues of $M_0$ are the lowered exponents, $\pm\epsilon$, each twice, and $0$. Since $B(\infty)=\mathds 1$, the residue at $\omb=\infty$ is still $-\mathcal N$, so $M_0+M_1=\mathcal N$. As $B$ is regular and invertible at $\omb=1$, $M_1=B(1)\,\mathcal N\,B(1)^{-1}$, and hence $M_1^J=B(1)\,\mathcal N^J B(1)^{-1}=0$ at any coupling. Both residues are therefore nilpotent at zero coupling, and every product of $2J-1$ of them vanishes there.

\subsection*{Solution for \texorpdfstring{$J=3$}{J=3} via KZ equations and coaction relations}
For $J=3$ the Baxter FDE factorises into two second-order equations. Two of the four solutions can be found by solving, with the second difference $\Box f(u)=f(u+i)-2f(u)+f(u-i)$,\begin{equation}
\left(u^3\Box + i\xi^3  +u\frac{(\Delta-3)(\Delta-1)}{4}\right) q(u)  =0\,,
\end{equation}
and the remaining two are obtained by the replacement $\xi^3\to-\xi^3$. Each factor gives a KZ equation with $3\times3$ residues
\begin{equation}
 M_0=\epsilon(E_{11}-E_{22})+(T-\epsilon^2)E_{21}-\epsilon T\,E_{31}-T\,E_{32},\qquad M_1=E_{12}+E_{23},
\end{equation}
where $T=\xi^3/(1-\epsilon)$ and $\epsilon=-\delta/2$. Every $S_w$ of Eq.~\eqref{eq:Sw} we computed, $w=3,5,7,9,11,15,19$, lies in the span of $S_0$, $S_3$ and $S_7$, with coefficients rational in $\epsilon$ and $T$ that for $w\geq11$ depend on the choice of $P_w$. The simplest relation is
\begin{equation}
 S_5=\frac{23\epsilon^4+378T^2}{47\epsilon^2}\,S_3+\frac{24}{47\epsilon^2}\,S_7+\frac{196\epsilon^4+759T^2}{47}\,S_0\,.
\end{equation}
At zeroth order in $\delta$, where $\epsilon=0$ and $T^2=\xi^6$, it reduces to $S_7=-\tfrac{63}{4}\,\xi^6S_3$, and $P_7(M_0,M_1)=-\tfrac{63}{4}\,\xi^6P_3(M_0,M_1)$. For the solution with asymptotics $u^{(3-\Delta)/2}$, which is $q_4$ in~\cite{Gurdogan2021CosmicWheels}, the Mellin integral at $u=0$ and $\delta=0$ is the entry $\Phi_{33}$ of the associator. Its coaction, the second formula in Eq.~\eqref{eq:coactionPsi}, is linear in $P_w(M_0,M_1)$, which gives Eq.~\eqref{eq:conj1}. With $\mu^2=-\xi^6$ for the coupling $\mu$ of~\cite{Gurdogan2021CosmicWheels}, this is the relation $\partial_7q^{\mathfrak m}(0)=\frac{63}{4}\,\mu^2\,\partial_3q^{\mathfrak m}(0)$ conjectured there.

For the anomalous dimension we write the quantisation condition as
\begin{equation}
 F(\epsilon,T)=\frac1T\operatorname{tr}\bigl(M_0\,\Phi^{-1}M_1^2\,\Phi\bigr)=0,
 \label{eq:j3-F}
\end{equation}
with $\partial_\epsilon F=-1$ at $\epsilon=T=0$. The relation for $S_5$ gives $P_7=c_7^{(3)}P_3+c_7^{(5)}P_5$ for $P_w=P_w(M_0,M_1)$, with $c_7^{(3)}=-\frac{63}{4}T^2-\frac{23}{24}\epsilon^4$ and $c_7^{(5)}=\frac{47}{24}\epsilon^2$, up to a multiple of $M_0$ and a matrix commuting with $M_1$, which drop out of $F$. Eq.~\eqref{eq:coactionCharge} then gives $\partial_7\epsilon=c_7^{(3)}\partial_3\epsilon+c_7^{(5)}\partial_5\epsilon$, which is Eq.~\eqref{eq:coactionDelta} with $T^2=4\xi^6/(2+\delta)^2$.

\subsection*{Solution for \texorpdfstring{$J=4$}{J=4} and other single-valued transfer matrix eigenvalues}
  For $J=4$ the Baxter FDE is
    \begin{equation}
      \Box\bigl(u^4\,\Box q\bigr)  +\Bigl(\frac{(\Delta-2)^2\,\Delta(\Delta-4)}{16}+\frac{c_3}{u^2}+\frac{\xi^8}{u^4}\Bigr)q
      +\Bigl(\tfrac14-b\Bigr)\Box q +\frac{\Delta(\Delta-4)}{2}\Bigl(u\,\Box(u\,q)-\tfrac14\,\Box q\Bigr)   =0\,,
  \end{equation}
with  the additional charges $b$ and $c_3$ that are also determined using quantisation.
With $\Delta=4-2\epsilon$, the KZ equation has the $8\times8$ residues
\begin{equation}
\begin{aligned}
 M_0={}&\epsilon\bigl(E_{11}+E_{22}-E_{33}-E_{88}+E_{71}+\tfrac12E_{86}\bigr)+E_{36}+E_{41}+E_{72}+E_{85}-2\epsilon^2E_{32}+\epsilon^3\bigl(\tfrac12E_{31}+E_{82}\bigr)+\tfrac32\epsilon^4E_{81}\\
 &+\xi^8\bigl(\xi^8\tilde c_3+\epsilon\tilde b\bigr)E_{61}+\epsilon\xi^{16}\tilde c_3\,E_{84}-\xi^8\bigl(\xi^8\tilde c_3-\epsilon\tilde b\bigr)E_{87},\\
 M_1={}&E_{12}+E_{23}-E_{38}-E_{47}+E_{65}-\tfrac\epsilon2\bigl(E_{33}-E_{88}\bigr)-\tfrac{\epsilon^2}4E_{32}-\tfrac{\epsilon^3}8E_{31}+\tfrac{\epsilon^4}{16}E_{81}-\frac{\xi^8}{(1-\epsilon)^2}E_{54}+\xi^8\tilde b\,E_{53}\\
 &+\xi^8\bigl(\xi^8\tilde c_3+\epsilon\tilde b\bigr)(E_{52}-E_{61})+\epsilon\xi^{16}\tilde c_3\,(E_{57}+E_{64})-\xi^8\bigl(\xi^8\tilde c_3-\epsilon\tilde b\bigr)E_{67},
\end{aligned}
\end{equation}
where $\tilde b$ and $\tilde c_3$ are related to the charges by\begin{equation}
  \begin{aligned}
    b&=\tfrac14-(1-2\epsilon)\,\xi^8\tilde b+\xi^{16}\tilde c_3-\tfrac12\,\epsilon^2(1+\epsilon-4\epsilon^2)\\
    c_3&=(1-\epsilon)^2\,\xi^{16}\tilde c_3\,.
  \end{aligned}
  \label{eq:j4-ab}
\end{equation}
At leading order the relations~\eqref{eq:quantsv} reduce to three equations for $\epsilon/\xi^8$, $\tilde b$ and $\tilde c_3$,
\begin{equation}
 \frac{\epsilon}{\xi^8}-10\zeta^{\rm sv}_5=0,\qquad
 \tilde b-2\zeta^{\rm sv}_3=0,\qquad
 \tilde c_3-\frac{\epsilon}{\xi^8}\bigl(\tilde b+2\zeta^{\rm sv}_3\bigr)=0,
 \label{eq:j4-initial}
\end{equation}
and solving the quantisation conditions order by order, with the Q-functions through $\xi^{32}$, we find
  \begin{align*}
    \left.\Delta\right|_{\xi^{8}} ={}& -20\,\zeta^{\rm sv}_{5},\\
    \left.\Delta\right|_{\xi^{16}} ={}& -400\,(\zeta^{\rm sv}_{5})^{2} +140\,(\zeta^{\rm sv}_{3})^{2}\zeta^{\rm sv}_{5} +96\,\zeta^{\rm sv}_{3,5,3} +1156\,\zeta^{\rm sv}_{11},\\
    \left.\Delta\right|_{\xi^{24}} ={}& -14000\,(\zeta^{\rm sv}_{5})^{3} +8400\,(\zeta^{\rm sv}_{3})^{2}(\zeta^{\rm sv}_{5})^{2} +5760\,\zeta^{\rm sv}_{5}\zeta^{\rm sv}_{3,5,3} +69360\,\zeta^{\rm sv}_{5}\zeta^{\rm sv}_{11} -280\,(\zeta^{\rm sv}_{3})^{4}\zeta^{\rm sv}_{5} -480\,(\zeta^{\rm sv}_{3})^{2}\zeta^{\rm sv}_{3,5,3} \\
    & -\tfrac{3338340}{29}\,(\zeta^{\rm sv}_{3})^{2}\zeta^{\rm sv}_{11} -\tfrac{148673200}{261}\,\zeta^{\rm sv}_{3}\zeta^{\rm sv}_{5}\zeta^{\rm sv}_{9} -\tfrac{2719080}{29}\,\zeta^{\rm sv}_{3}(\zeta^{\rm sv}_{7})^{2} +\tfrac{11691070}{203}\,(\zeta^{\rm sv}_{5})^{2}\zeta^{\rm sv}_{7} +3840\,\zeta^{\rm sv}_{3,3,5,3,3} -\tfrac{32160}{29}\,\zeta^{\rm sv}_{3,5,9} \\
    & +\tfrac{80640}{29}\,\zeta^{\rm sv}_{3,11,3} +\tfrac{7920}{203}\,\zeta^{\rm sv}_{5,7,5} -\tfrac{558360}{203}\,\zeta^{\rm sv}_{7,3,7} -\tfrac{205639480}{29}\,\zeta^{\rm sv}_{17}.
  \end{align*}
 \begin{align*}
  \left.b\right|_{\xi^{8}} ={}& - 2\,\zeta^{\rm sv}_{3},\\
  \left.b\right|_{\xi^{16}} ={}& 40\,\zeta^{\rm sv}_{3}\zeta^{\rm sv}_{5} + 90\,\zeta^{\rm sv}_{9} - 50\,(\zeta^{\rm sv}_{5})^2,\\
  \left.b\right|_{\xi^{24}} ={}& 1800\,\zeta^{\rm sv}_{3}(\zeta^{\rm sv}_{5})^2 - 192\,\zeta^{\rm sv}_{3}\zeta^{\rm sv}_{3,5,3} - 2312\,\zeta^{\rm sv}_{3} \zeta^{\rm sv}_{11} + \tfrac{650}{9}\,\zeta^{\rm sv}_{5}\zeta^{\rm sv}_{9} - 240\,(\zeta^{\rm sv}_{3})^{3}\zeta^{\rm sv}_{5} + 72\,\zeta^{\rm sv}_{3,9,3} + 144\,\zeta^{\rm sv}_{3,5,7}\\
  & + 209722\,\zeta^{\rm sv}_{15} - 1692\,(\zeta^{\rm sv}_{3})^2\zeta^{\rm sv}_{9} - 2006\,\zeta^{\rm sv}_{3}\zeta^{\rm sv}_{5}\zeta^{\rm sv}_{7} - 2100\,(\zeta^{\rm sv}_{5})^{3} + 480\,\zeta^{\rm sv}_{5}\zeta^{\rm sv}_{3,5,3} + 5780\,\zeta^{\rm sv}_{5}\zeta^{\rm sv}_{11} + 700\,(\zeta^{\rm sv}_{3}\zeta^{\rm sv}_{5})^2.
  \end{align*}
  \begin{align*}
  \left.c_3\right|_{\xi^{16}} ={}& 40\,\zeta^{\rm sv}_{3}\zeta^{\rm sv}_{5},\\
  \left.c_3\right|_{\xi^{24}} ={}& 800\,\zeta^{\rm sv}_{3}(\zeta^{\rm sv}_{5})^2 - 192\,\zeta^{\rm sv}_{3}\zeta^{\rm sv}_{3,5,3} - 2312\,\zeta^{\rm sv}_{3}\zeta^{\rm sv}_{11} - \tfrac{15550}{9}\,\zeta^{\rm sv}_{5}\zeta^{\rm sv}_{9} - 240\,(\zeta^{\rm sv}_{3})^{3}\zeta^{\rm sv}_{5},\\
  \left.c_3\right|_{\xi^{32}} ={}& 28000\,\zeta^{\rm sv}_{3}(\zeta^{\rm sv}_{5})^{3} - 11520\,\zeta^{\rm sv}_{3}\zeta^{\rm sv}_{5}\zeta^{\rm sv}_{3,5,3} - 138720\,\zeta^{\rm sv}_{3}\zeta^{\rm sv}_{5}\zeta^{\rm sv}_{11} - \tfrac{622000}{9}\,(\zeta^{\rm sv}_{5})^2\zeta^{\rm sv}_{9} - 15200\,(\zeta^{\rm sv}_{3})^{3}(\zeta^{\rm sv}_{5})^2\\
  & - 7680\,\zeta^{\rm sv}_{3}\zeta^{\rm sv}_{3,3,5,3,3} - \tfrac{1600}{7}\,\zeta^{\rm sv}_{5}\zeta^{\rm sv}_{2,3,5,3,2} - \tfrac{161280}{29}\,\zeta^{\rm sv}_{3}\zeta^{\rm sv}_{3,11,3} - \tfrac{15840}{203}\,\zeta^{\rm sv}_{3}\zeta^{\rm sv}_{5,7,5} + \tfrac{1116720}{203}\,\zeta^{\rm sv}_{3}\zeta^{\rm sv}_{7,3,7} + \tfrac{64320}{29}\,\zeta^{\rm sv}_{3}\zeta^{\rm sv}_{3,5,9}\\
  & - \tfrac{33410}{21}\,\zeta^{\rm sv}_{5}\zeta^{\rm sv}_{3,9,3} - \tfrac{165430}{49}\,\zeta^{\rm sv}_{5}\zeta^{\rm sv}_{3,5,7} + \tfrac{24880}{3}\,\zeta^{\rm sv}_{9}\zeta^{\rm sv}_{3,5,3} + 768\,(\zeta^{\rm sv}_{3})^{3}\zeta^{\rm sv}_{3,5,3} + \tfrac{411278960}{29}\,\zeta^{\rm sv}_{3}\zeta^{\rm sv}_{17} - \tfrac{241071160}{49}\,\zeta^{\rm sv}_{5}\zeta^{\rm sv}_{15}\\
  & + \tfrac{898790}{9}\,\zeta^{\rm sv}_{9}\zeta^{\rm sv}_{11} + \tfrac{6609632}{29}\,(\zeta^{\rm sv}_{3})^{3}\zeta^{\rm sv}_{11} + \tfrac{724081415}{609}\,(\zeta^{\rm sv}_{3})^2\zeta^{\rm sv}_{5}\zeta^{\rm sv}_{9} + \tfrac{5438160}{29}\,(\zeta^{\rm sv}_{3})^2(\zeta^{\rm sv}_{7})^2 - \tfrac{2200150}{29}\,\zeta^{\rm sv}_{3}(\zeta^{\rm sv}_{5})^2\zeta^{\rm sv}_{7}\\
  & - \tfrac{73700}{147}\,(\zeta^{\rm sv}_{5})^{4} + \tfrac{3800}{7}\,(\zeta^{\rm sv}_{3})^{5}\zeta^{\rm sv}_{5}.
  \end{align*}

Modulo inner derivations, $[M_1,Y]$ with $[Y,M_0]=0$, the matrices $S_3,\ldots,S_{13}$ of Eq.~\eqref{eq:Sw} span a six-dimensional space at generic charges, compared with two dimensions at $J=3$. At vanishing charges it collapses to two dimensions,
\begin{equation}
  S_7=-14\,\xi^8S_0\,,\quad
  S_9=-45\,\xi^8S_3+(\text{inner})\,,\quad
  S_{11}=-\tfrac{3877}{5}\,\xi^8S_5\,,\quad
  S_{15}=\tfrac{447407961}{5005}\,\xi^{16}S_3+(\text{inner})\,,
\end{equation}
for a particular choice of $P_{11}$ and $P_{15}$, so the weights fall into classes modulo 6, as they fall into classes modulo 4 at $J=3$. Applying Eq.~\eqref{eq:coactionCharge} to Eqs.~\eqref{eq:j4-initial} and their next orders, with the relation for $S_{11}$, gives for $k=-3877/5$
\begin{equation}
\begin{gathered}
 \partial_{11}\left.\Delta\right|_{\xi^{24}}=k\,\partial_5\left.\Delta\right|_{\xi^{16}}-31016\,\Bigl(\left.\Delta\right|_{\xi^{8}}+2\bigl(\left.b\right|_{\xi^{8}}\bigr)^2\Bigr),\\
 \partial_{11}\left.b\right|_{\xi^{24}}=k\,\partial_5\left.b\right|_{\xi^{16}},\qquad
 \partial_{11}\left.c_3\right|_{\xi^{24}}=k\,\partial_5\left.c_3\right|_{\xi^{16}},\\
 \partial_{11}\left.c_3\right|_{\xi^{32}}=k\,\partial_5\left.c_3\right|_{\xi^{24}}-31016\,\Bigl(2\bigl(\left.b\right|_{\xi^{8}}\bigr)^3+\left.c_3\right|_{\xi^{16}}\Bigr),
\end{gathered}
\end{equation}
which the coefficients above satisfy in the $f$-alphabet with respect to the basis of the MZV Data Mine~\cite{Blumlein2010DataMine,Schnetz2020HyperlogProcedures}, where $\partial_{11}\zeta^{\rm sv}_{3,5,3}=299$ and $\partial_w\zeta^{\rm sv}_w=2$.

\subsection*{Solution for \texorpdfstring{$J=5$}{J=5} at next-to-next-to-leading order}
For $J=5$ we follow the steps of the main text to find the four charges
through next-to-next-to-leading order. The Baxter FDE of
length five~\cite{Gromov2018Fishnet,GromovSever2020Holographic} reads
\begin{equation}
\begin{aligned}[t]
  \Box\bigl(u^5\,\Box q\bigr)
  +\frac{(\Delta-5)(\Delta+1)}{2}\Bigl(\tfrac12\,u\,\Box(u^2q)+\tfrac12\,u^2\,\Box(u\,q)
     -\tfrac18\,u\,\Box q-\tfrac18\,\Box(u\,q)+u\,q\Bigr)&\\
  +\Bigl(\tfrac54-b\Bigr)\tfrac12\bigl(u\,\Box q+\Box(u\,q)\bigr)
  +\Bigl(\frac{(\Delta-5)(\Delta-3)(\Delta-1)(\Delta+1)}{16}\,u+\frac{c_3}{u}+\frac{c_4}{u^3}+\frac{\xi^{10}}{u^5}\Bigr)q&=0\,.
\end{aligned}
\label{eq:j5-baxter}
\end{equation}
The free values of the charges $\Delta$, $b$, $c_3$ and $c_4$ are
$(5,\frac54,0,0)$, and we write $\Delta=5-2\epsilon$. The residues are

\begin{equation}
\begin{aligned}
 M_0={}&\epsilon(E_{11}+E_{22}-E_{44}-E_{55})+\epsilon^2(E_{32}+E_{43})
 +\kappa(E_{31}-E_{53})+\Bigl(\kappa+\frac{4b-5}{8}+\frac{\epsilon(\epsilon+1)}{4}\Bigr)(E_{41}+E_{52})\\
 &+\frac{\xi^5}{1-\epsilon}\bigl(-E_{46}-\epsilon E_{56}+E_{57}-E_{91}-\epsilon E_{10,1}+E_{10,2}\bigr)\\
 &+\frac{c_3}{\xi^5(1-\epsilon)}\bigl(E_{62}-\epsilon E_{61}\bigr)
 +\frac{c_4}{\xi^5(1-\epsilon)}\bigl(E_{71}+\epsilon E_{81}-E_{82}\bigr),\qquad M_1=\mathcal N-M_0,
\end{aligned}
\label{eq:j5-exact}
\end{equation}
with
\begin{equation}
 \kappa=\frac{2b-\frac52+\frac{2c_3}{(1-\epsilon)^2}+\epsilon(1-\epsilon)(2\epsilon^2+2\epsilon+1)}{4(2\epsilon-1)}.
\end{equation}

The relations~\eqref{eq:quantsv} force $c_3$ and $c_4$ to start at order $\xi^{20}$. With
$\epsilon=\xi^{10}\tilde\epsilon$, $b=\frac54+\xi^{10}\tilde b$,
$c_3=\xi^{20}\tilde c_3$ and $c_4=\xi^{20}\tilde c_4$, they reduce at leading order to four linear equations,
\begin{equation}
\begin{aligned}
 \tilde\epsilon&=35\zeta^{\rm sv}_7,&
 \tfrac14\tilde\epsilon+\tfrac12\tilde b&=-10\zeta^{\rm sv}_5,\\
 \tilde c_3&=-10\zeta^{\rm sv}_5\tilde\epsilon,&
 \tilde c_4&=\bigl(2\zeta^{\rm sv}_3-\tfrac52\zeta^{\rm sv}_5\bigr)\tilde\epsilon-5\zeta^{\rm sv}_5\tilde b.
\end{aligned}
\label{eq:j5-initial}
\end{equation}
The equations for the next coefficients are again
linear, and we find
\begin{equation}
\begin{aligned}
 \Delta={}&5-70\zeta^{\rm sv}_{7}\,\xi^{10}-\Bigl(4900(\zeta^{\rm sv}_{7})^{2}+\tfrac{675449}{6}\zeta^{\rm sv}_{15}-160\zeta^{\rm sv}_{7,3,5}-4970\zeta^{\rm sv}_{3}\zeta^{\rm sv}_{5}\zeta^{\rm sv}_{7}-\tfrac{7360}{3}(\zeta^{\rm sv}_{5})^{3}\Bigr)\xi^{20}+O(\xi^{30}),\\
 b={}&\tfrac54-\bigl(20\zeta^{\rm sv}_{5}+\tfrac{35}{2}\zeta^{\rm sv}_{7}\bigr)\xi^{10}+\Bigl(350\zeta^{\rm sv}_{5}\zeta^{\rm sv}_{7}+39365\zeta^{\rm sv}_{13}-40\zeta^{\rm sv}_{7,3,3}-80\zeta^{\rm sv}_{5,5,3}+70(\zeta^{\rm sv}_{3})^{2}\zeta^{\rm sv}_{7}+600\zeta^{\rm sv}_{3}(\zeta^{\rm sv}_{5})^{2}\\
 &-\tfrac{3675}{2}(\zeta^{\rm sv}_{7})^{2}-\tfrac{675449}{24}\zeta^{\rm sv}_{15}+40\zeta^{\rm sv}_{7,3,5}+\tfrac{2485}{2}\zeta^{\rm sv}_{3}\zeta^{\rm sv}_{5}\zeta^{\rm sv}_{7}+\tfrac{1840}{3}(\zeta^{\rm sv}_{5})^{3}\Bigr)\xi^{20}+O(\xi^{30}),\\
 c_3={}&-350\zeta^{\rm sv}_{5}\zeta^{\rm sv}_{7}\,\xi^{20}-\Bigl(24500\zeta^{\rm sv}_{5}(\zeta^{\rm sv}_{7})^{2}+\tfrac{3377245}{6}\zeta^{\rm sv}_{5}\zeta^{\rm sv}_{15}-\tfrac{865445}{3}\zeta^{\rm sv}_{7}\zeta^{\rm sv}_{13}-800\zeta^{\rm sv}_{5}\zeta^{\rm sv}_{7,3,5}+2800\zeta^{\rm sv}_{7}\zeta^{\rm sv}_{7,3,3}\\
 &-3220\zeta^{\rm sv}_{7}\zeta^{\rm sv}_{5,5,3}-35350\zeta^{\rm sv}_{3}(\zeta^{\rm sv}_{5})^{2}\zeta^{\rm sv}_{7}-\tfrac{36800}{3}(\zeta^{\rm sv}_{5})^{4}+2450(\zeta^{\rm sv}_{3})^{2}(\zeta^{\rm sv}_{7})^{2}\Bigr)\xi^{30}+O(\xi^{40}),\\
 c_4={}&\bigl(70\zeta^{\rm sv}_{3}\zeta^{\rm sv}_{7}+100(\zeta^{\rm sv}_{5})^{2}\bigr)\xi^{20}+\Bigl(4900\zeta^{\rm sv}_{3}(\zeta^{\rm sv}_{7})^{2}+7000(\zeta^{\rm sv}_{5})^{2}\zeta^{\rm sv}_{7}+\tfrac{675449}{6}\zeta^{\rm sv}_{3}\zeta^{\rm sv}_{15}-393650\zeta^{\rm sv}_{5}\zeta^{\rm sv}_{13}-\tfrac{305795}{3}\zeta^{\rm sv}_{7}\zeta^{\rm sv}_{11}\\
 &-160\zeta^{\rm sv}_{3}\zeta^{\rm sv}_{7,3,5}+400\zeta^{\rm sv}_{5}\zeta^{\rm sv}_{7,3,3}+800\zeta^{\rm sv}_{5}\zeta^{\rm sv}_{5,5,3}+1260\zeta^{\rm sv}_{7}\zeta^{\rm sv}_{5,3,3}-\tfrac{25360}{3}\zeta^{\rm sv}_{3}(\zeta^{\rm sv}_{5})^{3}-3570(\zeta^{\rm sv}_{3})^{2}\zeta^{\rm sv}_{5}\zeta^{\rm sv}_{7}\Bigr)\xi^{30}+O(\xi^{40}).
\end{aligned}
\label{eq:j5-charges}
\end{equation}
The leading term of $\Delta$ agrees with the
contribution $-\binom84\zeta^{\rm sv}_7$ of the wheel graph with five
spokes~\cite{Broadhurst1985Wheels,GurdoganKazakov2016}, and the next term with
the value of the double-wheel graphs conjectured in~\cite{GurdoganKazakov2016}
from the double-wrapping corrections of~\cite{AhnBajnokBombardelliNepomechie2011}.

We write the coefficients in single-valued MZVs with the Datamine tables of HyperlogProcedures~\cite{Schnetz2020HyperlogProcedures}. At next-to-next-to-leading order the equations for
the new coefficients are again linear, and they give
{\allowdisplaybreaks\small\setlength{\jot}{2pt}
\begin{align}
\left.\Delta\right|_{\xi^{30}}={}&-600250(\zeta^{\rm sv}_{7})^{3}+33600\zeta^{\rm sv}_{7}\zeta^{\rm sv}_{7,3,5}-23640715\zeta^{\rm sv}_{7}\zeta^{\rm sv}_{15}+1043700\zeta^{\rm sv}_{3}\zeta^{\rm sv}_{5}(\zeta^{\rm sv}_{7})^{2}+515200(\zeta^{\rm sv}_{5})^{3}\zeta^{\rm sv}_{7}-4800\zeta^{\rm sv}_{7,3,5,5,3}\nonumber\\
 &-2400\zeta^{\rm sv}_{7,3,7,3,3}+\tfrac{727040}{57}\zeta^{\rm sv}_{7,5,3,3,5}+\tfrac{480800}{57}\zeta^{\rm sv}_{7,5,3,5,3}-\tfrac{488800}{57}\zeta^{\rm sv}_{7,5,5,3,3}-\tfrac{1703600}{57}\zeta^{\rm sv}_{7,7,3,3,3}-\tfrac{161280}{19}\zeta^{\rm sv}_{9,3,3,3,5}\nonumber\\
 &-\tfrac{33600}{19}\zeta^{\rm sv}_{9,3,3,5,3}+\tfrac{4222400}{171}\zeta^{\rm sv}_{9,3,5,3,3}-\tfrac{1456000}{171}\zeta^{\rm sv}_{9,5,3,3,3}+\tfrac{1820000}{57}\zeta^{\rm sv}_{11,3,3,3,3}+\tfrac{59673917476728655}{1129265427367}\zeta^{\rm sv}_{11,7,5}\nonumber\\
 &+\tfrac{20820334508769278155}{81307110770424}\zeta^{\rm sv}_{11,9,3}-\tfrac{10865709255627485825}{9034123418936}\zeta^{\rm sv}_{13,3,7}-\tfrac{62774934163936685}{161323632481}\zeta^{\rm sv}_{13,5,5}-17640\zeta^{\rm sv}_{3}\zeta^{\rm sv}_{7}\zeta^{\rm sv}_{5,5,3}\nonumber\\
 &-\tfrac{20404127477856357085}{27102370256808}\zeta^{\rm sv}_{13,7,3}+\tfrac{126314701797218580529}{40653555385212}\zeta^{\rm sv}_{15,3,5}+\tfrac{246224133782483987071}{81307110770424}\zeta^{\rm sv}_{15,5,3}-\tfrac{4045720}{57}\zeta^{\rm sv}_{5}\zeta^{\rm sv}_{7}\zeta^{\rm sv}_{5,3,3}\nonumber\\
 &-\tfrac{615141012155855963615}{40653555385212}\zeta^{\rm sv}_{17,3,3}+\tfrac{7741126897569153753499217}{54204740513616}\zeta^{\rm sv}_{23}-\tfrac{2779040}{171}\zeta^{\rm sv}_{3}\zeta^{\rm sv}_{5}\zeta^{\rm sv}_{7,3,5}-\tfrac{2912000}{513}\zeta^{\rm sv}_{3}\zeta^{\rm sv}_{5}\zeta^{\rm sv}_{9,3,3}\nonumber\\
 &+72000(\zeta^{\rm sv}_{5})^{2}\zeta^{\rm sv}_{5,5,3}+800(\zeta^{\rm sv}_{5})^{2}\zeta^{\rm sv}_{7,3,3}+\tfrac{7394469271611129886441}{121960666155636}\zeta^{\rm sv}_{3}\zeta^{\rm sv}_{5}\zeta^{\rm sv}_{15}-\tfrac{8795675937746923320355}{54204740513616}\zeta^{\rm sv}_{3}\zeta^{\rm sv}_{7}\zeta^{\rm sv}_{13}\nonumber\\
 &-\tfrac{1210765800}{19}\zeta^{\rm sv}_{3}\zeta^{\rm sv}_{9}\zeta^{\rm sv}_{11}+\tfrac{1574918110143055109755}{13551185128404}(\zeta^{\rm sv}_{5})^{2}\zeta^{\rm sv}_{13}+\tfrac{5926443829902249229925}{7743534359088}\zeta^{\rm sv}_{5}\zeta^{\rm sv}_{7}\zeta^{\rm sv}_{11}-\tfrac{728000}{57}(\zeta^{\rm sv}_{3})^{3}\zeta^{\rm sv}_{5}\zeta^{\rm sv}_{9}\nonumber\\
 &+\tfrac{1157087672594991382385}{1935883589772}\zeta^{\rm sv}_{5}(\zeta^{\rm sv}_{9})^{2}+\tfrac{161162327592593063770735}{162614221540848}(\zeta^{\rm sv}_{7})^{2}\zeta^{\rm sv}_{9}+14700(\zeta^{\rm sv}_{3})^{3}(\zeta^{\rm sv}_{7})^{2}-\tfrac{56721280}{171}\zeta^{\rm sv}_{3}(\zeta^{\rm sv}_{5})^{4}\nonumber\\
 &-\tfrac{54794180}{171}(\zeta^{\rm sv}_{3})^{2}(\zeta^{\rm sv}_{5})^{2}\zeta^{\rm sv}_{7},\label{eq:j5-nnlo-Delta}\\[12pt]
\left.b\right|_{\xi^{30}}={}&73500\zeta^{\rm sv}_{5}(\zeta^{\rm sv}_{7})^{2}-8820\zeta^{\rm sv}_{7}\zeta^{\rm sv}_{5,5,3}-800\zeta^{\rm sv}_{5}\zeta^{\rm sv}_{7,3,5}+\tfrac{3377245}{6}\zeta^{\rm sv}_{5}\zeta^{\rm sv}_{15}+\tfrac{7401205}{3}\zeta^{\rm sv}_{7}\zeta^{\rm sv}_{13}+7350(\zeta^{\rm sv}_{3})^{2}(\zeta^{\rm sv}_{7})^{2}\nonumber\\
 &+6650\zeta^{\rm sv}_{3}(\zeta^{\rm sv}_{5})^{2}\zeta^{\rm sv}_{7}-\tfrac{36800}{3}(\zeta^{\rm sv}_{5})^{4}+3840\zeta^{\rm sv}_{5,5,3,5,3}+7424\zeta^{\rm sv}_{5,5,5,3,3}-3200\zeta^{\rm sv}_{7,3,3,3,5}-1280\zeta^{\rm sv}_{7,3,3,5,3}\nonumber\\
 &-1280\zeta^{\rm sv}_{7,3,5,3,3}-\tfrac{10590234349}{153545}\zeta^{\rm sv}_{9,5,7}+\tfrac{449751049414}{197415}\zeta^{\rm sv}_{9,9,3}-\tfrac{185583434501}{61418}\zeta^{\rm sv}_{11,3,7}-\tfrac{36059502956}{21935}\zeta^{\rm sv}_{13,3,5}-600\zeta^{\rm sv}_{7,3,7,3,3}\nonumber\\
 &+\tfrac{13456480093}{21935}\zeta^{\rm sv}_{13,5,3}-\tfrac{404657646971}{65805}\zeta^{\rm sv}_{15,3,3}+\tfrac{5489438123318747287}{38693340}\zeta^{\rm sv}_{21}+7000\zeta^{\rm sv}_{3}\zeta^{\rm sv}_{7}\zeta^{\rm sv}_{5,3,3}-160(\zeta^{\rm sv}_{3})^{2}\zeta^{\rm sv}_{7,3,5}\nonumber\\
 &+3200\zeta^{\rm sv}_{3}\zeta^{\rm sv}_{5}\zeta^{\rm sv}_{5,5,3}+6400\zeta^{\rm sv}_{3}\zeta^{\rm sv}_{5}\zeta^{\rm sv}_{7,3,3}-16000(\zeta^{\rm sv}_{5})^{2}\zeta^{\rm sv}_{5,3,3}+\tfrac{675449}{6}(\zeta^{\rm sv}_{3})^{2}\zeta^{\rm sv}_{15}-\tfrac{235686286354}{4387}\zeta^{\rm sv}_{3}\zeta^{\rm sv}_{5}\zeta^{\rm sv}_{13}\nonumber\\
 &-\tfrac{15236787635819}{368508}\zeta^{\rm sv}_{3}\zeta^{\rm sv}_{7}\zeta^{\rm sv}_{11}-19356480\zeta^{\rm sv}_{3}(\zeta^{\rm sv}_{9})^{2}+\tfrac{2373269200124}{153545}(\zeta^{\rm sv}_{5})^{2}\zeta^{\rm sv}_{11}+\tfrac{123907642512341}{460635}\zeta^{\rm sv}_{5}\zeta^{\rm sv}_{7}\zeta^{\rm sv}_{9}\nonumber\\
 &+\tfrac{1831507914013}{30709}(\zeta^{\rm sv}_{7})^{3}+\tfrac{26740}{3}(\zeta^{\rm sv}_{3})^{3}\zeta^{\rm sv}_{5}\zeta^{\rm sv}_{7}-\tfrac{103360}{3}(\zeta^{\rm sv}_{3})^{2}(\zeta^{\rm sv}_{5})^{3}+11200\zeta^{\rm sv}_{7}\zeta^{\rm sv}_{7,3,5}-\tfrac{23640715}{3}\zeta^{\rm sv}_{7}\zeta^{\rm sv}_{15}\nonumber\\
 &+347900\zeta^{\rm sv}_{3}\zeta^{\rm sv}_{5}(\zeta^{\rm sv}_{7})^{2}+\tfrac{515200}{3}(\zeta^{\rm sv}_{5})^{3}\zeta^{\rm sv}_{7}-1200\zeta^{\rm sv}_{7,3,5,5,3}+\tfrac{181760}{57}\zeta^{\rm sv}_{7,5,3,3,5}+\tfrac{120200}{57}\zeta^{\rm sv}_{7,5,3,5,3}-\tfrac{122200}{57}\zeta^{\rm sv}_{7,5,5,3,3}\nonumber\\
 &-\tfrac{425900}{57}\zeta^{\rm sv}_{7,7,3,3,3}-\tfrac{40320}{19}\zeta^{\rm sv}_{9,3,3,3,5}-\tfrac{8400}{19}\zeta^{\rm sv}_{9,3,3,5,3}+\tfrac{1055600}{171}\zeta^{\rm sv}_{9,3,5,3,3}-\tfrac{364000}{171}\zeta^{\rm sv}_{9,5,3,3,3}+\tfrac{455000}{57}\zeta^{\rm sv}_{11,3,3,3,3}\nonumber\\
 &+\tfrac{59673917476728655}{4517061709468}\zeta^{\rm sv}_{11,7,5}+\tfrac{20820334508769278155}{325228443081696}\zeta^{\rm sv}_{11,9,3}-\tfrac{10865709255627485825}{36136493675744}\zeta^{\rm sv}_{13,3,7}-\tfrac{62774934163936685}{645294529924}\zeta^{\rm sv}_{13,5,5}\nonumber\\
 &-\tfrac{20404127477856357085}{108409481027232}\zeta^{\rm sv}_{13,7,3}+\tfrac{126314701797218580529}{162614221540848}\zeta^{\rm sv}_{15,3,5}+\tfrac{246224133782483987071}{325228443081696}\zeta^{\rm sv}_{15,5,3}-4410\zeta^{\rm sv}_{3}\zeta^{\rm sv}_{7}\zeta^{\rm sv}_{5,5,3}\nonumber\\
 &-\tfrac{615141012155855963615}{162614221540848}\zeta^{\rm sv}_{17,3,3}+\tfrac{7741126897569153753499217}{216818962054464}\zeta^{\rm sv}_{23}-\tfrac{1011430}{57}\zeta^{\rm sv}_{5}\zeta^{\rm sv}_{7}\zeta^{\rm sv}_{5,3,3}-\tfrac{694760}{171}\zeta^{\rm sv}_{3}\zeta^{\rm sv}_{5}\zeta^{\rm sv}_{7,3,5}\nonumber\\
 &-\tfrac{728000}{513}\zeta^{\rm sv}_{3}\zeta^{\rm sv}_{5}\zeta^{\rm sv}_{9,3,3}+18000(\zeta^{\rm sv}_{5})^{2}\zeta^{\rm sv}_{5,5,3}+200(\zeta^{\rm sv}_{5})^{2}\zeta^{\rm sv}_{7,3,3}+\tfrac{7394469271611129886441}{487842664622544}\zeta^{\rm sv}_{3}\zeta^{\rm sv}_{5}\zeta^{\rm sv}_{15}\nonumber\\
 &-\tfrac{8795675937746923320355}{216818962054464}\zeta^{\rm sv}_{3}\zeta^{\rm sv}_{7}\zeta^{\rm sv}_{13}-\tfrac{302691450}{19}\zeta^{\rm sv}_{3}\zeta^{\rm sv}_{9}\zeta^{\rm sv}_{11}+\tfrac{1574918110143055109755}{54204740513616}(\zeta^{\rm sv}_{5})^{2}\zeta^{\rm sv}_{13}-\tfrac{182000}{57}(\zeta^{\rm sv}_{3})^{3}\zeta^{\rm sv}_{5}\zeta^{\rm sv}_{9}\nonumber\\
 &+\tfrac{5926443829902249229925}{30974137436352}\zeta^{\rm sv}_{5}\zeta^{\rm sv}_{7}\zeta^{\rm sv}_{11}+\tfrac{1157087672594991382385}{7743534359088}\zeta^{\rm sv}_{5}(\zeta^{\rm sv}_{9})^{2}+\tfrac{161162327592593063770735}{650456886163392}(\zeta^{\rm sv}_{7})^{2}\zeta^{\rm sv}_{9}\nonumber\\
 &+3675(\zeta^{\rm sv}_{3})^{3}(\zeta^{\rm sv}_{7})^{2}-\tfrac{13698545}{171}(\zeta^{\rm sv}_{3})^{2}(\zeta^{\rm sv}_{5})^{2}\zeta^{\rm sv}_{7}-\tfrac{14180320}{171}\zeta^{\rm sv}_{3}(\zeta^{\rm sv}_{5})^{4},\label{eq:j5-nnlo-b}\\[12pt]
\left.c_3\right|_{\xi^{40}}={}&-3001250\zeta^{\rm sv}_{5}(\zeta^{\rm sv}_{7})^{3}+450800(\zeta^{\rm sv}_{7})^{2}\zeta^{\rm sv}_{5,5,3}+168000\zeta^{\rm sv}_{5}\zeta^{\rm sv}_{7}\zeta^{\rm sv}_{7,3,5}-392000(\zeta^{\rm sv}_{7})^{2}\zeta^{\rm sv}_{7,3,3}-118203575\zeta^{\rm sv}_{5}\zeta^{\rm sv}_{7}\zeta^{\rm sv}_{15}\nonumber\\
 &+\tfrac{121162300}{3}(\zeta^{\rm sv}_{7})^{2}\zeta^{\rm sv}_{13}-343000(\zeta^{\rm sv}_{3})^{2}(\zeta^{\rm sv}_{7})^{3}+6688500\zeta^{\rm sv}_{3}(\zeta^{\rm sv}_{5})^{2}(\zeta^{\rm sv}_{7})^{2}+2576000(\zeta^{\rm sv}_{5})^{4}\zeta^{\rm sv}_{7}-7360\zeta^{\rm sv}_{5,5,3}\zeta^{\rm sv}_{7,3,5}\nonumber\\
 &-\tfrac{1326507000}{7001}\zeta^{\rm sv}_{7}\zeta^{\rm sv}_{5,5,3,5,3}+\tfrac{9175622680}{7001}\zeta^{\rm sv}_{7}\zeta^{\rm sv}_{5,5,5,3,3}+6400\zeta^{\rm sv}_{7,3,3}\zeta^{\rm sv}_{7,3,5}+\tfrac{15535327}{3}\zeta^{\rm sv}_{15}\zeta^{\rm sv}_{5,5,3}-\tfrac{13508980}{3}\zeta^{\rm sv}_{15}\zeta^{\rm sv}_{7,3,3}\nonumber\\
 &-\tfrac{1978160}{3}\zeta^{\rm sv}_{13}\zeta^{\rm sv}_{7,3,5}-24000\zeta^{\rm sv}_{5}\zeta^{\rm sv}_{7,3,5,5,3}-12000\zeta^{\rm sv}_{5}\zeta^{\rm sv}_{7,3,7,3,3}+\tfrac{3635200}{57}\zeta^{\rm sv}_{5}\zeta^{\rm sv}_{7,5,3,3,5}+\tfrac{2404000}{57}\zeta^{\rm sv}_{5}\zeta^{\rm sv}_{7,5,3,5,3}\nonumber\\
 &-\tfrac{2444000}{57}\zeta^{\rm sv}_{5}\zeta^{\rm sv}_{7,5,5,3,3}-\tfrac{8518000}{57}\zeta^{\rm sv}_{5}\zeta^{\rm sv}_{7,7,3,3,3}-\tfrac{806400}{19}\zeta^{\rm sv}_{5}\zeta^{\rm sv}_{9,3,3,3,5}-\tfrac{168000}{19}\zeta^{\rm sv}_{5}\zeta^{\rm sv}_{9,3,3,5,3}+\tfrac{21112000}{171}\zeta^{\rm sv}_{5}\zeta^{\rm sv}_{9,3,5,3,3}\nonumber\\
 &-\tfrac{7280000}{171}\zeta^{\rm sv}_{5}\zeta^{\rm sv}_{9,5,3,3,3}+\tfrac{9100000}{57}\zeta^{\rm sv}_{5}\zeta^{\rm sv}_{11,3,3,3,3}+\tfrac{26446725200}{21003}\zeta^{\rm sv}_{7}\zeta^{\rm sv}_{7,3,3,3,5}+\tfrac{30823419200}{21003}\zeta^{\rm sv}_{7}\zeta^{\rm sv}_{7,3,3,5,3}\nonumber\\
 &+\tfrac{34133187200}{21003}\zeta^{\rm sv}_{7}\zeta^{\rm sv}_{7,3,5,3,3}-\tfrac{107800000}{7001}\zeta^{\rm sv}_{7}\zeta^{\rm sv}_{8,6,5,1,1}+\tfrac{57315104000}{63009}\zeta^{\rm sv}_{7}\zeta^{\rm sv}_{9,3,3,3,3}+\tfrac{1629936000}{7001}\zeta^{\rm sv}_{7}\zeta^{\rm sv}_{10,4,5,1,1}\nonumber\\
 &-\tfrac{2716560000}{7001}\zeta^{\rm sv}_{7}\zeta^{\rm sv}_{10,6,3,1,1}+\tfrac{298369587383643275}{1129265427367}\zeta^{\rm sv}_{5}\zeta^{\rm sv}_{11,7,5}+\tfrac{104101672543846390775}{81307110770424}\zeta^{\rm sv}_{5}\zeta^{\rm sv}_{11,9,3}+\tfrac{16701827423}{36}\zeta^{\rm sv}_{13}\zeta^{\rm sv}_{15}\nonumber\\
 &-\tfrac{54328546278137429125}{9034123418936}\zeta^{\rm sv}_{5}\zeta^{\rm sv}_{13,3,7}-\tfrac{313874670819683425}{161323632481}\zeta^{\rm sv}_{5}\zeta^{\rm sv}_{13,5,5}-\tfrac{102020637389281785425}{27102370256808}\zeta^{\rm sv}_{5}\zeta^{\rm sv}_{13,7,3}\nonumber\\
 &+\tfrac{631573508986092902645}{40653555385212}\zeta^{\rm sv}_{5}\zeta^{\rm sv}_{15,3,5}+\tfrac{1231120668912419935355}{81307110770424}\zeta^{\rm sv}_{5}\zeta^{\rm sv}_{15,5,3}-\tfrac{3075705060779279818075}{40653555385212}\zeta^{\rm sv}_{5}\zeta^{\rm sv}_{17,3,3}\nonumber\\
 &-\tfrac{672298603726147577}{43121595348}\zeta^{\rm sv}_{7}\zeta^{\rm sv}_{9,5,7}+\tfrac{1294005936536841017}{2395644186}\zeta^{\rm sv}_{7}\zeta^{\rm sv}_{9,9,3}-\tfrac{19910001078987566305}{28747730232}\zeta^{\rm sv}_{7}\zeta^{\rm sv}_{11,3,7}+\tfrac{741440}{3}(\zeta^{\rm sv}_{5})^{3}\zeta^{\rm sv}_{5,5,3}\nonumber\\
 &-\tfrac{157883134507636202}{399274031}\zeta^{\rm sv}_{7}\zeta^{\rm sv}_{13,3,5}+\tfrac{222702819763728549}{1597096124}\zeta^{\rm sv}_{7}\zeta^{\rm sv}_{13,5,3}-\tfrac{1519499112296212243}{1105681932}\zeta^{\rm sv}_{7}\zeta^{\rm sv}_{15,3,3}+\tfrac{306400}{3}(\zeta^{\rm sv}_{5})^{3}\zeta^{\rm sv}_{7,3,3}\nonumber\\
 &+\tfrac{38705634487845768767496085}{54204740513616}\zeta^{\rm sv}_{5}\zeta^{\rm sv}_{23}+\tfrac{1462423697824944738531989}{46438641144}\zeta^{\rm sv}_{7}\zeta^{\rm sv}_{21}-\tfrac{5618977000}{7001}\zeta^{\rm sv}_{3}(\zeta^{\rm sv}_{7})^{2}\zeta^{\rm sv}_{5,3,3}\nonumber\\
 &-\tfrac{1571123820}{7001}\zeta^{\rm sv}_{3}\zeta^{\rm sv}_{5}\zeta^{\rm sv}_{7}\zeta^{\rm sv}_{5,5,3}+\tfrac{1774622796800}{399057}(\zeta^{\rm sv}_{5})^{2}\zeta^{\rm sv}_{7}\zeta^{\rm sv}_{5,3,3}-\tfrac{1816712800}{7001}(\zeta^{\rm sv}_{3})^{2}\zeta^{\rm sv}_{7}\zeta^{\rm sv}_{7,3,5}-\tfrac{17999200}{171}\zeta^{\rm sv}_{3}(\zeta^{\rm sv}_{5})^{2}\zeta^{\rm sv}_{7,3,5}\nonumber\\
 &-\tfrac{965888000}{7001}(\zeta^{\rm sv}_{3})^{2}\zeta^{\rm sv}_{7}\zeta^{\rm sv}_{9,3,3}-\tfrac{14560000}{513}\zeta^{\rm sv}_{3}(\zeta^{\rm sv}_{5})^{2}\zeta^{\rm sv}_{9,3,3}-\tfrac{7660055200}{21003}\zeta^{\rm sv}_{3}\zeta^{\rm sv}_{5}\zeta^{\rm sv}_{7}\zeta^{\rm sv}_{7,3,3}+\tfrac{983558962435}{21003}(\zeta^{\rm sv}_{3})^{2}\zeta^{\rm sv}_{7}\zeta^{\rm sv}_{15}\nonumber\\
 &+\tfrac{39031801607909603946305}{121960666155636}\zeta^{\rm sv}_{3}(\zeta^{\rm sv}_{5})^{2}\zeta^{\rm sv}_{15}-\tfrac{10661465088958100239164340560295}{554937057543088992464}\zeta^{\rm sv}_{3}\zeta^{\rm sv}_{5}\zeta^{\rm sv}_{7}\zeta^{\rm sv}_{13}-\tfrac{6053829000}{19}\zeta^{\rm sv}_{3}\zeta^{\rm sv}_{5}\zeta^{\rm sv}_{9}\zeta^{\rm sv}_{11}\nonumber\\
 &-\tfrac{177071575013643642565}{9582576744}\zeta^{\rm sv}_{3}(\zeta^{\rm sv}_{7})^{2}\zeta^{\rm sv}_{11}-\tfrac{56855487145100}{7001}\zeta^{\rm sv}_{3}\zeta^{\rm sv}_{7}(\zeta^{\rm sv}_{9})^{2}+\tfrac{23212739995750570577845}{40653555385212}(\zeta^{\rm sv}_{5})^{3}\zeta^{\rm sv}_{13}\nonumber\\
 &+\tfrac{10367685650464153357766686897447}{3091792177740067243728}(\zeta^{\rm sv}_{5})^{2}\zeta^{\rm sv}_{7}\zeta^{\rm sv}_{11}+\tfrac{5785438362974956911925}{1935883589772}(\zeta^{\rm sv}_{5})^{2}(\zeta^{\rm sv}_{9})^{2}-\tfrac{4924304000}{7001}(\zeta^{\rm sv}_{3})^{4}\zeta^{\rm sv}_{7}\zeta^{\rm sv}_{9}\nonumber\\
 &+\tfrac{3436610987264570676396428167060961}{64927635732541412118288}\zeta^{\rm sv}_{5}(\zeta^{\rm sv}_{7})^{2}\zeta^{\rm sv}_{9}+\tfrac{503883018255887642095}{43121595348}(\zeta^{\rm sv}_{7})^{4}-\tfrac{3640000}{57}(\zeta^{\rm sv}_{3})^{3}(\zeta^{\rm sv}_{5})^{2}\zeta^{\rm sv}_{9}\nonumber\\
 &-\tfrac{316616636000}{63009}(\zeta^{\rm sv}_{3})^{3}\zeta^{\rm sv}_{5}(\zeta^{\rm sv}_{7})^{2}+\tfrac{2063438251000}{1197171}(\zeta^{\rm sv}_{3})^{2}(\zeta^{\rm sv}_{5})^{3}\zeta^{\rm sv}_{7}-\tfrac{346534400}{171}\zeta^{\rm sv}_{3}(\zeta^{\rm sv}_{5})^{5},\label{eq:j5-nnlo-c3}\\[12pt]
\left.c_4\right|_{\xi^{40}}={}&600250\zeta^{\rm sv}_{3}(\zeta^{\rm sv}_{7})^{3}+857500(\zeta^{\rm sv}_{5})^{2}(\zeta^{\rm sv}_{7})^{2}+176400(\zeta^{\rm sv}_{7})^{2}\zeta^{\rm sv}_{5,3,3}+112000\zeta^{\rm sv}_{5}\zeta^{\rm sv}_{7}\zeta^{\rm sv}_{5,5,3}-33600\zeta^{\rm sv}_{3}\zeta^{\rm sv}_{7}\zeta^{\rm sv}_{7,3,5}\nonumber\\
 &-16000(\zeta^{\rm sv}_{5})^{2}\zeta^{\rm sv}_{7,3,5}+56000\zeta^{\rm sv}_{5}\zeta^{\rm sv}_{7}\zeta^{\rm sv}_{7,3,3}+23640715\zeta^{\rm sv}_{3}\zeta^{\rm sv}_{7}\zeta^{\rm sv}_{15}+\tfrac{33772450}{3}(\zeta^{\rm sv}_{5})^{2}\zeta^{\rm sv}_{15}-55111000\zeta^{\rm sv}_{5}\zeta^{\rm sv}_{7}\zeta^{\rm sv}_{13}\nonumber\\
 &-\tfrac{42811300}{3}(\zeta^{\rm sv}_{7})^{2}\zeta^{\rm sv}_{11}-847700(\zeta^{\rm sv}_{3})^{2}\zeta^{\rm sv}_{5}(\zeta^{\rm sv}_{7})^{2}-1852200\zeta^{\rm sv}_{3}(\zeta^{\rm sv}_{5})^{3}\zeta^{\rm sv}_{7}-\tfrac{736000}{3}(\zeta^{\rm sv}_{5})^{5}+\tfrac{133320040}{1871}\zeta^{\rm sv}_{7}\zeta^{\rm sv}_{5,3,5,3,3}\nonumber\\
 &+\tfrac{2442172040}{5613}\zeta^{\rm sv}_{7}\zeta^{\rm sv}_{5,5,3,3,3}+\tfrac{45892000}{5613}\zeta^{\rm sv}_{7}\zeta^{\rm sv}_{6,6,5,1,1}-2880\zeta^{\rm sv}_{5,3,3}\zeta^{\rm sv}_{7,3,5}+1600(\zeta^{\rm sv}_{5,5,3})^{2}+1600\zeta^{\rm sv}_{5,5,3}\zeta^{\rm sv}_{7,3,3}\nonumber\\
 &+400(\zeta^{\rm sv}_{7,3,3})^{2}+2026347\zeta^{\rm sv}_{15}\zeta^{\rm sv}_{5,3,3}-1574600\zeta^{\rm sv}_{13}\zeta^{\rm sv}_{5,5,3}-787300\zeta^{\rm sv}_{13}\zeta^{\rm sv}_{7,3,3}+\tfrac{698960}{3}\zeta^{\rm sv}_{11}\zeta^{\rm sv}_{7,3,5}+4800\zeta^{\rm sv}_{3}\zeta^{\rm sv}_{7,3,5,5,3}\nonumber\\
 &+2400\zeta^{\rm sv}_{3}\zeta^{\rm sv}_{7,3,7,3,3}-\tfrac{727040}{57}\zeta^{\rm sv}_{3}\zeta^{\rm sv}_{7,5,3,3,5}-\tfrac{480800}{57}\zeta^{\rm sv}_{3}\zeta^{\rm sv}_{7,5,3,5,3}+\tfrac{488800}{57}\zeta^{\rm sv}_{3}\zeta^{\rm sv}_{7,5,5,3,3}+\tfrac{1703600}{57}\zeta^{\rm sv}_{3}\zeta^{\rm sv}_{7,7,3,3,3}\nonumber\\
 &+\tfrac{161280}{19}\zeta^{\rm sv}_{3}\zeta^{\rm sv}_{9,3,3,3,5}+\tfrac{33600}{19}\zeta^{\rm sv}_{3}\zeta^{\rm sv}_{9,3,3,5,3}-\tfrac{4222400}{171}\zeta^{\rm sv}_{3}\zeta^{\rm sv}_{9,3,5,3,3}+\tfrac{1456000}{171}\zeta^{\rm sv}_{3}\zeta^{\rm sv}_{9,5,3,3,3}-\tfrac{1820000}{57}\zeta^{\rm sv}_{3}\zeta^{\rm sv}_{11,3,3,3,3}\nonumber\\
 &-38400\zeta^{\rm sv}_{5}\zeta^{\rm sv}_{5,5,3,5,3}-74240\zeta^{\rm sv}_{5}\zeta^{\rm sv}_{5,5,5,3,3}+32000\zeta^{\rm sv}_{5}\zeta^{\rm sv}_{7,3,3,3,5}+12800\zeta^{\rm sv}_{5}\zeta^{\rm sv}_{7,3,3,5,3}+12800\zeta^{\rm sv}_{5}\zeta^{\rm sv}_{7,3,5,3,3}\nonumber\\
 &-\tfrac{1725609200}{5613}\zeta^{\rm sv}_{7}\zeta^{\rm sv}_{7,3,3,3,3}+\tfrac{87024000}{1871}\zeta^{\rm sv}_{7}\zeta^{\rm sv}_{8,6,3,1,1}-\tfrac{59673917476728655}{1129265427367}\zeta^{\rm sv}_{3}\zeta^{\rm sv}_{11,7,5}-\tfrac{20820334508769278155}{81307110770424}\zeta^{\rm sv}_{3}\zeta^{\rm sv}_{11,9,3}\nonumber\\
 &+\tfrac{10865709255627485825}{9034123418936}\zeta^{\rm sv}_{3}\zeta^{\rm sv}_{13,3,7}+\tfrac{62774934163936685}{161323632481}\zeta^{\rm sv}_{3}\zeta^{\rm sv}_{13,5,5}+\tfrac{20404127477856357085}{27102370256808}\zeta^{\rm sv}_{3}\zeta^{\rm sv}_{13,7,3}\nonumber\\
 &-\tfrac{126314701797218580529}{40653555385212}\zeta^{\rm sv}_{3}\zeta^{\rm sv}_{15,3,5}-\tfrac{246224133782483987071}{81307110770424}\zeta^{\rm sv}_{3}\zeta^{\rm sv}_{15,5,3}+\tfrac{615141012155855963615}{40653555385212}\zeta^{\rm sv}_{3}\zeta^{\rm sv}_{17,3,3}\nonumber\\
 &+\tfrac{21180468698}{30709}\zeta^{\rm sv}_{5}\zeta^{\rm sv}_{9,5,7}-\tfrac{899502098828}{39483}\zeta^{\rm sv}_{5}\zeta^{\rm sv}_{9,9,3}+\tfrac{927917172505}{30709}\zeta^{\rm sv}_{5}\zeta^{\rm sv}_{11,3,7}+\tfrac{72119005912}{4387}\zeta^{\rm sv}_{5}\zeta^{\rm sv}_{13,3,5}\nonumber\\
 &-\tfrac{26912960186}{4387}\zeta^{\rm sv}_{5}\zeta^{\rm sv}_{13,5,3}+\tfrac{809315293942}{13161}\zeta^{\rm sv}_{5}\zeta^{\rm sv}_{15,3,3}-\tfrac{819333753525678800}{46734236523}\zeta^{\rm sv}_{7}\zeta^{\rm sv}_{9,3,7}+\tfrac{40764896084733040}{46734236523}\zeta^{\rm sv}_{7}\zeta^{\rm sv}_{9,5,5}\nonumber\\
 &-\tfrac{213545915842750820}{15578078841}\zeta^{\rm sv}_{7}\zeta^{\rm sv}_{11,3,5}+\tfrac{938953454170625}{192321961}\zeta^{\rm sv}_{7}\zeta^{\rm sv}_{11,5,3}-\tfrac{17989733676776275}{576965883}\zeta^{\rm sv}_{7}\zeta^{\rm sv}_{13,3,3}-\tfrac{5901397913}{36}\zeta^{\rm sv}_{11}\zeta^{\rm sv}_{15}\nonumber\\
 &-\tfrac{7741126897569153753499217}{54204740513616}\zeta^{\rm sv}_{3}\zeta^{\rm sv}_{23}-\tfrac{5489438123318747287}{3869334}\zeta^{\rm sv}_{5}\zeta^{\rm sv}_{21}+\tfrac{63000087209616212709475}{124624630728}\zeta^{\rm sv}_{7}\zeta^{\rm sv}_{19}\nonumber\\
 &+\tfrac{1549603225}{4}(\zeta^{\rm sv}_{13})^{2}-\tfrac{70170520}{5613}(\zeta^{\rm sv}_{3})^{2}\zeta^{\rm sv}_{7}\zeta^{\rm sv}_{5,5,3}-\tfrac{3351701500}{35549}\zeta^{\rm sv}_{3}\zeta^{\rm sv}_{5}\zeta^{\rm sv}_{7}\zeta^{\rm sv}_{5,3,3}+\tfrac{2231840}{171}(\zeta^{\rm sv}_{3})^{2}\zeta^{\rm sv}_{5}\zeta^{\rm sv}_{7,3,5}\nonumber\\
 &+\tfrac{2912000}{513}(\zeta^{\rm sv}_{3})^{2}\zeta^{\rm sv}_{5}\zeta^{\rm sv}_{9,3,3}+\tfrac{185004400}{5613}(\zeta^{\rm sv}_{3})^{2}\zeta^{\rm sv}_{7}\zeta^{\rm sv}_{7,3,3}-128000\zeta^{\rm sv}_{3}(\zeta^{\rm sv}_{5})^{2}\zeta^{\rm sv}_{5,5,3}-76800\zeta^{\rm sv}_{3}(\zeta^{\rm sv}_{5})^{2}\zeta^{\rm sv}_{7,3,3}\nonumber\\
 &+115840(\zeta^{\rm sv}_{5})^{3}\zeta^{\rm sv}_{5,3,3}-\tfrac{7119875238297269284561}{121960666155636}(\zeta^{\rm sv}_{3})^{2}\zeta^{\rm sv}_{5}\zeta^{\rm sv}_{15}+\tfrac{19517673755116875035507245}{101417069500975536}(\zeta^{\rm sv}_{3})^{2}\zeta^{\rm sv}_{7}\zeta^{\rm sv}_{13}\nonumber\\
 &+\tfrac{1210765800}{19}(\zeta^{\rm sv}_{3})^{2}\zeta^{\rm sv}_{9}\zeta^{\rm sv}_{11}+\tfrac{25731182782928373699200975}{59449049158308348}\zeta^{\rm sv}_{3}(\zeta^{\rm sv}_{5})^{2}\zeta^{\rm sv}_{13}-\tfrac{782368752717492156785}{1935883589772}\zeta^{\rm sv}_{3}\zeta^{\rm sv}_{5}(\zeta^{\rm sv}_{9})^{2}\nonumber\\
 &-\tfrac{25432998264423984308075257389080065}{45733430854845043720121712}\zeta^{\rm sv}_{3}\zeta^{\rm sv}_{5}\zeta^{\rm sv}_{7}\zeta^{\rm sv}_{11}-\tfrac{2436602777293295438912347570215}{3474920663691592106992}\zeta^{\rm sv}_{3}(\zeta^{\rm sv}_{7})^{2}\zeta^{\rm sv}_{9}\nonumber\\
 &-\tfrac{41731484920792}{276381}(\zeta^{\rm sv}_{5})^{3}\zeta^{\rm sv}_{11}-\tfrac{383021738582485875576038}{159462407709423}(\zeta^{\rm sv}_{5})^{2}\zeta^{\rm sv}_{7}\zeta^{\rm sv}_{9}-\tfrac{68858435196330360375230}{478387223128269}\zeta^{\rm sv}_{5}(\zeta^{\rm sv}_{7})^{3}\nonumber\\
 &+\tfrac{728000}{57}(\zeta^{\rm sv}_{3})^{4}\zeta^{\rm sv}_{5}\zeta^{\rm sv}_{9}+\tfrac{1059538025}{16839}(\zeta^{\rm sv}_{3})^{4}(\zeta^{\rm sv}_{7})^{2}+\tfrac{6409828460}{106647}(\zeta^{\rm sv}_{3})^{3}(\zeta^{\rm sv}_{5})^{2}\zeta^{\rm sv}_{7}+\tfrac{118440880}{171}(\zeta^{\rm sv}_{3})^{2}(\zeta^{\rm sv}_{5})^{4}.\label{eq:j5-nnlo-c4}
\end{align}}

\end{document}